\documentclass[conference,letterpaper]{IEEEtran}
\IEEEoverridecommandlockouts
\usepackage[T1]{fontenc}
\usepackage{amsmath,amssymb,amsthm,bm}
\usepackage{graphicx,xcolor,cite}
\usepackage[colorlinks=true,citecolor=purple,linkcolor=black,urlcolor=black]{hyperref}
\newtheorem{theorem}{Theorem}
\newtheorem{lemma}{Lemma}
\newtheorem{problem}{Problem}
\newcommand{\E}{\mathbb E}
\newcommand{\tr}{\operatorname{tr}}
\newcommand{\Cov}{\operatorname{Cov}}
\newcommand{\Var}{\operatorname{Var}}
\newcommand{\diag}{\operatorname{diag}}
\newcommand{\argmin}{\operatorname*{arg\,min}}
\newcommand{\argmax}{\operatorname*{arg\,max}}
\newcommand{\full}{\mathrm{full}}
\newcommand{\norm}[1]{\left\lVert#1\right\rVert}
\newcommand{\aff}[1]{\textsuperscript{#1}}

\title{Remote Fusion Estimation of Correlated Wiener Processes: Age versus Memory}
\author{\IEEEauthorblockN{Aimin Li\aff{$\dagger$},~\textit{Member,~IEEE}, Elif Uysal\aff{$\ddagger$},~\textit{Fellow,~IEEE}, and Mikael Skoglund\aff{$\dagger$},~\textit{Fellow,~IEEE}}
\IEEEauthorblockA{\aff{$\dagger$}\,KTH Royal Institute of Technology, Stockholm, Sweden. Email: \{aiminl, skoglund\}@kth.se\\
\aff{$\ddagger$}\,Middle East Technical University (METU), Ankara, T\"{u}rkiye. Email: uelif@metu.edu.tr}}
\begin{document}
\maketitle

\begin{abstract}
We study remote estimation of correlated Wiener processes. A \emph{pull-based} receiver samples one source at a time over a shared channel with random delay. For independent sources with equal variance rates, minimizing the mean-square error (MSE) reduces to minimizing the sum of age of information (AoI) over all sources. We prove that neither correlation nor receiver memory alone breaks this reduction; only their combination can. We show that the minimum MSE equals the variance-rate-weighted AoI minus a \emph{fusion gain}, the error removed by fusion. Under \emph{memory one}, which keeps only the latest sample per source, the samples are absolute levels whose growing variance buries recent changes. We prove that, counterintuitively, age still suffices however strong the correlation: minimizing the weighted AoI also minimizes the long-run MSE. Under \emph{full history}, which keeps every sample, differencing two readings of one source exposes shared recent changes. Age then no longer suffices: schedules with equal ages can differ in MSE. For this receiver, we prove that the posterior covariance is a sufficient statistic and design a scheduler that chooses the source and the wait via at most one cubic equation per source. It outperforms age-based rules in every correlation topology we test.
\end{abstract}

\section{Introduction}\label{sec:intro}
The age of information (AoI), the time since the latest received sample was generated, rests on a simple premise: a new sample makes earlier ones obsolete. For a single Wiener source under \emph{pull-based} sampling, this premise holds exactly. The latest sample summarizes all earlier ones, so the mean-square error (MSE) equals the variance rate times the AoI~\cite{Sun2020}. Remote estimation thus reduces to AoI minimization, where the sole decision is when to sample~\cite{SunUpdateWait2017}. For independent sources with equal variance rates, the MSE is proportional to the sum of AoI over all sources, and the decision expands to which source to sample and when. Maximum-age-first (MAF) scheduling with an optimal sampler solves this problem~\cite{Bedewy2021}. Monitoring networks, however, rarely observe independent signals: nearby weather stations track the same front, and bridge strain gauges sense the same traffic. Reading one sensor also informs the receiver about the others, so a fresh sample may repeat what the receiver already knows. Age, computed per source, does not capture this redundancy. Correlation then seems to make age itself obsolete.

Value-of-information scheduling instead ranks samples by the estimation error they remove~\cite{Ayan2019,Ornee2026}. Goal-oriented designs value them by their effect on the receiver's decisions~\cite{LiWCM2024,LiTIT2026,UysalLi2026}. Correlation across sensors has been studied through random fields and common observations~\cite{JiangZhou2019,Kalor2019}. Tripathi and Modiano let an update refresh another source with a fixed probability~\cite{Tripathi2024}. Fidler et al.\ value distant correlated samples by a two-dimensional age~\cite{Fidler2026}. Ramakanth et al.\ bound the error of discrete-time correlated Wiener sources by weighted AoI~\cite{Ramakanth2025}. Shisher et al.\ express the inference error as a nonseparable function of the ages~\cite{Shisher2026}. Closest to our work, Cosandal et al.\ pull sensors of a discrete-time joint Markov source by model predictive control on a value-dependent belief~\cite{Cosandal2025}. Beyond age, Vitus et al.\ schedule sensors on the Kalman covariance in discrete time~\cite{Vitus2012}. Le Ny et al.\ do so in continuous time for independent systems~\cite{LeNy2011}. Chakraborty and Sun show that a receiver buffer helps a single non-Markovian source~\cite{Chakraborty2024}. Yet for two correlated sources whose latest samples are fused, our earlier work shows that AoI and MSE still share the long-run optimum~\cite{LiUysal2025}. Correlation alone thus need not break the reduction to AoI. For correlated sources, existing analyses rely on age proxies or fix the receiver memory, leaving two questions open: \emph{what, beyond correlation, breaks the reduction to AoI}, and \emph{how should one then sample and schedule}?

\begin{figure}[t]
\centering
\includegraphics[width=0.9\columnwidth]{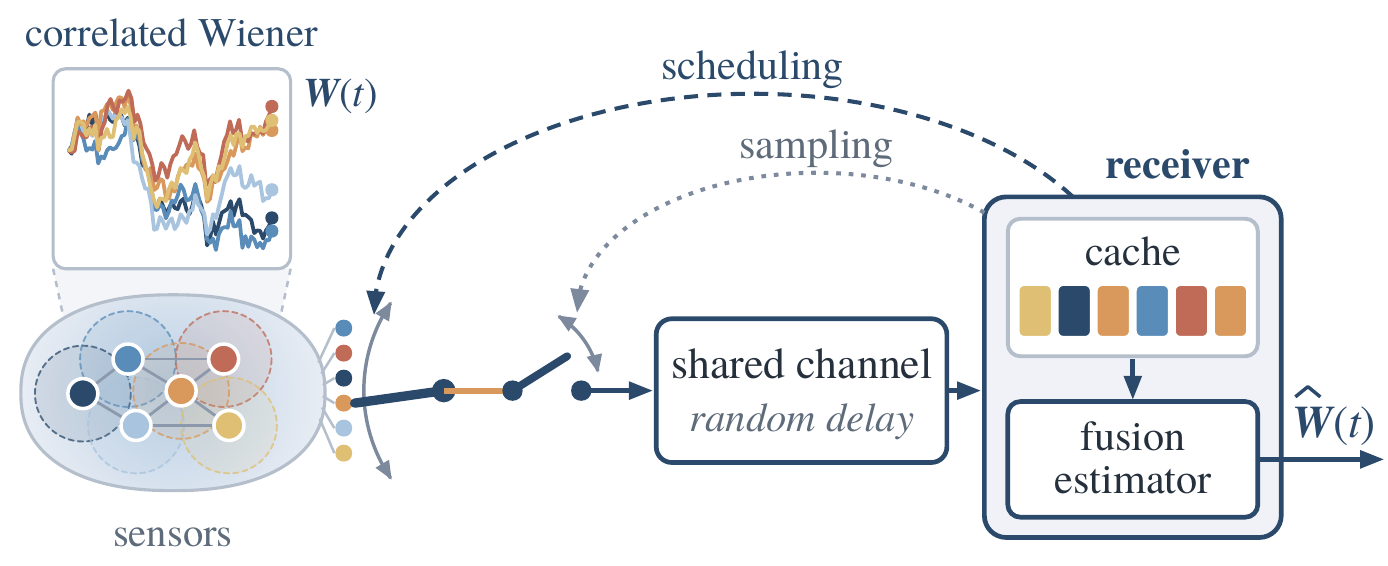}
\caption{System model. The scheduler selects which of the $N$ correlated sensors to sample, the sampler selects when, and the receiver fuses the delivered samples into $\widehat{\bm W}(t)$.}
\label{fig:system}
\end{figure}
To answer the first question, we show in Theorem~\ref{lem:mse} that for every receiver history and every policy, the MSE equals the variance-rate-weighted AoI minus a nonnegative \emph{fusion gain}, the error reduction from fusing correlated samples:
\begin{equation}\label{eq:introdecomp}
\underbrace{\epsilon_{\mathcal H}(t)}_{\text{MSE}}=\underbrace{\textstyle\sum_{k}w_k\Delta_k(t)}_{\text{weighted AoI}}-\underbrace{\mathcal G_{\mathcal H}(t)}_{\text{fusion gain}\,\ge0},
\end{equation}
where $\mathcal H\in\{1,\full\}$ denotes the receiver history, and $w_k$ and $\Delta_k(t)$ are the variance rate and the AoI of source~$k$.\footnote{If the sources are independent, a sample of one source carries no information about the others, and a source's latest sample summarizes its earlier ones. Fusion then yields no gain: $\mathcal G_{\mathcal H}(t)=0$ for every receiver history.} The weighted AoI depends only on the policy, so $\mathcal H$ affects the MSE only through the \emph{fusion gain}. We compare the two cases:
\begin{itemize}
\item \emph{Memory one} ($\mathcal H=1$) keeps only the latest sample of each source, like a dashboard. We prove that, counterintuitively, age still suffices however strong the correlation: the long-run \emph{fusion gain} vanishes whenever the weighted AoI is minimized (Theorem~\ref{thm:equivalence}).
\item \emph{Full history} ($\mathcal H=\full$) keeps every delivered sample, like an archive. We prove that age no longer suffices: the gain can persist, and schedules with the same weighted AoI at every time can differ in MSE (Lemma~\ref{thm:order}).
\end{itemize}
\emph{The samples that age deems obsolete thus decide whether age suffices}: neither correlation nor memory alone breaks the reduction to AoI; only their combination can.

Under \emph{memory one}, what remains is weighted-AoI minimization, which is open for the unequal weights common in practice and solved for equal weights~\cite{Bedewy2021}. The second question thus concerns \emph{full history}, where a sample's value becomes spatiotemporal: it depends on which sensor is read, when, and what the receiver holds, a record that grows unboundedly with every delivery. The age vector used by existing policies is then no longer a sufficient state~\cite{Bedewy2021,Kadota2018,Hsu2020,Maatouk2021}. Yet we prove that all decision-relevant information in this growing record compresses into a fixed-size state: the $N\times N$ posterior covariance matrix is a sufficient statistic for sampling and scheduling (\mbox{Theorem~\ref{thm:covariance}}). Using this matrix as the state, we cast the problem as a \emph{semi-Markov decision process} (SMDP), whose Bellman equation couples the source choice with the wait over a high-dimensional state. We linearize the value function and obtain a scheduler (Section~\ref{sec:control}) that chooses the source by a closed-form covariance index and sets the wait via one cubic equation per source (Theorem~\ref{lem:cubic}). It attains the lowest MSE in every correlation topology we test (Section~\ref{sec:numerics}).

\section{System Model and Problem Formulation}\label{sec:model}

\subsection{Correlated Sources}\label{sec:sources}
Consider $N$ sensors, indexed by $\mathcal N\triangleq\{1,\dots,N\}$, that monitor correlated quantities, such as temperatures at $N$ sites driven by shared and local weather disturbances. Sensor $k$ monitors source $W_k(t)\in\mathbb R$, and $\bm W(t)\triangleq(W_1(t),\dots,W_N(t))^\top$ evolves as
\begin{equation}\label{eq:source}
\mathrm d\bm W(t)=\bm A\,\mathrm d\bm B(t),\qquad \bm W(0)=\bm 0,
\end{equation}
where $\bm B(t)\in\mathbb R^{N_0}$, $N_0\ge N$, collects independent standard Wiener processes and $\bm A\in\mathbb R^{N\times N_0}$ has rank $N$. Hence $\Cov(\bm W(t),\bm W(s))=\min\{t,s\}\bm\Sigma$ with $\bm\Sigma\triangleq\bm A\bm A^\top\succ0$, where $\Sigma_{jk}$ is the covariance rate of sources $j$ and $k$, and $w_k\triangleq\Sigma_{kk}$ is the variance rate of source~$k$.

\subsection{Sampling, Scheduling, and Estimation}
We consider \textit{pull-based communications}, where a scheduler, a sampler, and a fusion estimator at the receiver are connected to the $N$ sensors through a shared channel with random delay (Fig.~\ref{fig:system}). Under the \emph{generate-at-will} model, a sensor takes a sample only upon request, and the scheduler issues a new request only after the previous sample is delivered. At each decision epoch $D_i$ ($i=0,1,\dots$, with $D_0=0$), the scheduler selects a source $m_i\in\mathcal N$ and the sampler selects a waiting time $Z_i\in\mathbb R_+$. Sensor $m_i$ then samples $W_{m_i}(S_i)$ at $S_i=D_i+Z_i$, and the sample, together with its source index and sampling time, is delivered to the estimator at $D_{i+1}=S_i+Y_{i+1}$. We assume that the service times $Y_i$ are i.i.d.\ positive random variables, independent of $\bm W$, with finite mean $\mu\triangleq\E[Y_1]$ and second moment $\mu_2\triangleq\E[Y_1^2]$.

The receiver knows $\bm A$ and the distribution of $Y_1$, and it observes the timing record $\mathcal T_t\triangleq\{(m_i,S_i,D_{i+1}):D_{i+1}\le t\}$. Receivers differ in one respect only: the \emph{receiver history} $\mathcal H\in\{1,\full\}$, which specifies the delivered samples that the estimator retains, starting from $\bm W(0)=\bm 0$: under \emph{memory one} ($\mathcal H=1$), only the latest sample of each source; under \emph{full history} ($\mathcal H=\full$), every delivered sample. We index the $n$ retained samples by $\ell=1,\dots,n$, the $\ell$th taken from source $k_\ell\in\mathcal N$ at time $u_\ell\in(0,t]$, and stack their values into $\bm V_{\mathcal H}(t)\triangleq\bigl(W_{k_1}(u_1),\dots,W_{k_n}(u_n)\bigr)^\top\in\mathbb R^n$.

A scheduling policy maps $(\mathcal T_{D_i},\bm V_{\mathcal H}(D_i))$ to $m_i\in\mathcal N$, a sampling policy maps it to $Z_i\in\mathbb R_+$, and a causal fusion estimator maps $(\bm V_{\mathcal H}(t),\mathcal T_t)$ to $\widetilde{\bm W}(t)\in\mathbb R^N$ at each $t\ge0$. Scheduling and sampling may be randomized, with randomization independent of $\bm W$ and of the service times. We denote the class of causal scheduling and sampling pairs $\pi$ by $\Pi_{\rm c}$, and call $\pi$ \emph{signal-independent} if it does not use the sample values $\bm V_{\mathcal H}(D_i)$; these pairs form the subclass $\Pi\subseteq\Pi_{\rm c}$.

We restrict $\pi$ to $\Pi$. Under \emph{full history}, this restriction loses nothing (Theorem~\ref{thm:covariance}). Under \emph{memory one}, we need it. Otherwise, a policy could set each wait to an invertible function of the latest sample. The receiver reads each wait from the timing record $\mathcal T_t$, so it could recover every discarded sample, and \emph{memory one} would become \emph{full history} (Appendix~\ref{app:equivalence}).

We measure the freshness of source $k$ by its AoI, the time elapsed since its latest delivered sample was taken,
\begin{equation}\label{eq:aoi}
\Delta_k(t)\triangleq t-U_k(t),
\end{equation}
where $U_k(t)\triangleq\max\{S_i:m_i=k,\,D_{i+1}\le t\}$, with $U_k(t)=0$ if no such sample exists; $\Delta_k(t)$ depends only on $\mathcal T_t$.

\subsection{Problem Formulation}
For a fixed receiver history $\mathcal H$, we jointly design sampling, scheduling, and estimation to minimize the long-run MSE.
\begin{problem}[Joint sampling, scheduling, and estimation]\label{prob:joint}
\begin{equation}\label{eq:joint}
\inf_{\pi\in\Pi}\ \inf_{\widetilde{\bm W}}\
\limsup_{T\to\infty}\frac1T\,
\E_\pi\!\int_0^T\norm{\bm W(t)-\widetilde{\bm W}(t)}^2\,\mathrm dt,
\end{equation}
where the inner infimum ranges over causal fusion estimators.
\end{problem}
We solve Problem~\ref{prob:joint} from the inside out, starting with the optimal estimator, which fuses all retained samples.
\begin{lemma}[Optimal fusion estimation]\label{lem:estimator}
For every receiver history $\mathcal H$ and every policy $\pi\in\Pi$, the optimal estimator in Problem~\ref{prob:joint} is, at every time $t\ge0$,
\begin{equation}\label{eq:mmse}
\widehat{\bm W}_{\mathcal H}(t)=\bm\Gamma_{\mathcal H}\bm K_{\mathcal H}^{-1}\bm V_{\mathcal H}(t),
\end{equation}
where $\bm K_{\mathcal H}\in\mathbb S_{++}^n$ is the covariance of $\bm V_{\mathcal H}(t)$ and $\bm\Gamma_{\mathcal H}\in\mathbb R^{N\times n}$ is its cross-covariance with $\bm W(t)$, both given $\mathcal T_t$, i.e.,
\begin{equation}\label{eq:gram}
(\bm K_{\mathcal H})_{\ell\ell'}=\Sigma_{k_\ell k_{\ell'}}\min\{u_\ell,u_{\ell'}\},\quad (\bm\Gamma_{\mathcal H})_{k\ell}=u_\ell\Sigma_{kk_\ell},
\end{equation}
and $\mathbb S_{++}^n$ is the set of $n\times n$ symmetric positive-definite matrices. Before the first delivery, $n=0$ and $\widehat{\bm W}_{\mathcal H}(t)=\bm 0$.
\end{lemma}
\begin{proof}See Appendix~\ref{app:estimator} for the proof.\end{proof}
For independent sources, diagonal $\bm\Sigma$ decouples $\bm K_{\mathcal H}$, so Lemma~\ref{lem:estimator} reduces to the zero-order hold (ZOH) $\widetilde W_k(t)=W_k(U_k(t))$~\cite{Fountoulakis2023,Luo2025,LiTCOM2024,Maatouk2020}. For correlated sources, $\bm K_{\mathcal H}^{-1}$ couples samples across sources and time, lowering the MSE.
Since Lemma~\ref{lem:estimator} holds for every $\pi$, estimation separates from sampling and scheduling. Comparing~\eqref{eq:mmse} with the ZOH, which ignores correlation, we reveal how the MSE relates to AoI. 
\begin{theorem}[MSE decomposition]\label{lem:mse}
For every receiver history $\mathcal H$ and $\pi\in\Pi$, the ZOH error $\bm\xi\triangleq(W_k(t)-W_k(U_k(t)))_{k\in\mathcal N}$ has an MSE equal to the weighted AoI,
\begin{equation}\label{eq:zoh}
\E\bigl[\norm{\bm\xi}^2\bigm|\mathcal T_t\bigr]=\sum_{k\in\mathcal N}w_k\Delta_k(t),
\end{equation}
and the MSE of~\eqref{eq:mmse} is smaller by a \emph{fusion gain}:
\begin{align}
\epsilon_{\mathcal H}(t)&\triangleq\E\Bigl[\norm{\bm W(t)-\widehat{\bm W}_{\mathcal H}(t)}^2\Bigm|\mathcal T_t\Bigr]\nonumber\\
&=\sum_{k\in\mathcal N}w_k\Delta_k(t)-\mathcal G_{\mathcal H}(t),\label{eq:epsilon}
\end{align}
where $\mathcal G_{\mathcal H}(t)\triangleq\tr(\bm L_{\mathcal H}\bm K_{\mathcal H}^{-1}\bm L_{\mathcal H}^\top)\ge0$ with $\bm L_{\mathcal H}\triangleq\Cov(\bm\xi,\bm V_{\mathcal H}(t)\mid\mathcal T_t)$.
\end{theorem}
\begin{proof}See Appendix~\ref{app:baseline} for the proof.\end{proof}
By Theorem~\ref{lem:mse}, the expected long-run time average of~\eqref{eq:epsilon} transforms Problem~\ref{prob:joint} into the following equivalent problem.
\begin{problem}[Sampling and scheduling]\label{prob:sched}
\begin{equation}\label{eq:problem}
\inf_{\pi\in\Pi}\ \limsup_{T\to\infty}\frac1T\,\E_\pi\!\int_0^T\Bigl(\sum_{k\in\mathcal N}w_k\Delta_k(t)-\underbrace{\mathcal G_{\mathcal H}(t)}_{\text{fusion gain}}\Bigr)\mathrm dt.
\end{equation}
\end{problem}
We denote by $J_{\mathcal H}(\pi)$ the objective of Problem~\ref{prob:sched} under a policy $\pi$. Problem~\ref{prob:sched} recovers earlier problems as special cases. For diagonal $\bm\Sigma$, each $\xi_k$ is independent of all retained samples, so the \emph{fusion gain} vanishes and Problem~\ref{prob:sched} reduces to weighted-AoI minimization. With one source, it is the sampling problem of~\cite{Sun2020}. With independent sources of equal variance rates, it is the sum-of-AoI minimization of~\cite{Bedewy2021}. For general $\bm\Sigma$, the \emph{fusion gain} couples the sampling times and sources of all retained samples, so one would expect weighted-AoI-optimal policies to lose optimality. We prove that the receiver history decides whether they do (Section~\ref{sec:memory}) and design a scheduler for the case where they do (Section~\ref{sec:control}).

\section{When Age Suffices and When It Does Not}\label{sec:memory}
By Theorem~\ref{lem:mse}, correlation enters Problem~\ref{prob:sched} only through the \emph{fusion gain}. We determine when this gain survives in the long run and whether age still suffices.

\subsection{Memory One: Vanishing Gain}\label{sec:memoryone}
For each $t$, we condition on $\mathcal T_t$ and omit it and time arguments where clear. Under \emph{memory one}, the receiver retains $\bm V_1=(W_1(U_1),\dots,W_N(U_N))^\top$, whose entries are absolute levels: their covariance $(\bm K_1)_{jk}=\Sigma_{jk}\min\{U_j,U_k\}$ grows with the elapsed time, whereas their cross-covariance with the ZOH error $\bm\xi$ in Theorem~\ref{lem:mse}, $(\bm L_1)_{jk}=\Sigma_{jk}(U_k-U_j)^+$ with $x^+\triangleq\max\{x,0\}$, grows only with the offsets between sampling times. Thus, $\mathcal G_1=\tr(\bm L_1\bm K_1^{-1}\bm L_1^\top)\le\kappa_{\bm\Sigma}\max_k(M-U_k)^2/M$, where $M\triangleq\max_kU_k$ is the latest sampling time and $\kappa_{\bm\Sigma}$ depends only on $\bm\Sigma$. The accumulating common history buries the recent changes that fusion could exploit, so the gain can persist only if the ages grow unboundedly.

Growing ages, however, raise the long-run weighted AoI
\begin{equation}\label{eq:avgage}
\bar\Delta(\pi)\triangleq\limsup_{T\to\infty}\frac1T\,\E_\pi\!\int_0^T\sum_{k\in\mathcal N}w_k\Delta_k(t)\,\mathrm dt
\end{equation}
above its infimum $\bar\Delta^\star$ over $\Pi$. We therefore examine whether the \emph{fusion gain} can still bring the MSE $J_1(\pi)$ below $\bar\Delta^\star$.
\begin{theorem}[Sufficiency of age]\label{thm:equivalence}
Under \emph{memory one}, every policy $\pi\in\Pi$ satisfies
\begin{equation}\label{eq:sandwich}
\alpha\bigl(\bar\Delta(\pi)-\bar\Delta^\star\bigr)\le J_1(\pi)-\bar\Delta^\star\le\bar\Delta(\pi)-\bar\Delta^\star,
\end{equation}
where $\alpha\triangleq\lambda_{\min}(\bm\Sigma)/\max_kw_k\in(0,1]$.
\end{theorem}
\begin{proof}See Appendix~\ref{app:equivalence} for the proof.\end{proof}
Since $\alpha>0$, \eqref{eq:sandwich} gives $J_1(\pi)\ge\bar\Delta^\star$, with equality if and only if \mbox{$\bar\Delta(\pi)=\bar\Delta^\star$}. Intuitively, even if all other sources were known exactly, source $k$ would keep an MSE of at least $\alpha w_k\Delta_k(t)$, which grows with its age. Under \emph{memory one}, age thus suffices however strong the correlation: weighted-AoI minimization and Problem~\ref{prob:sched} have the same optimal value and policies, under which the long-run \emph{fusion gain} vanishes.

\subsection{Full History: Persistent Gain}\label{sec:retained}
\emph{Full history} keeps the older samples that \emph{memory one} discards. Age ignores them, yet we prove that they matter for scheduling, however weak the correlation. Subtracting an older sample $W_j(u')$ from a newer one $W_j(u)$ reveals an increment whose variance, \mbox{$w_j(u-u')$}, does not grow with time, unlike that of a level, $w_ju$. The increment thus stays correlated with recent changes of other sources, so the \emph{fusion gain} can persist.

This gain depends on the sampling order, not on age alone. To show this, we consider four sources with $w_k=1$ that form two independent pairs, $\{1,2\}$ and $\{3,4\}$, each with correlation $0<|r|<1$. Under zero wait and deterministic service $Y\equiv d$, we compare two cyclic orders with the same weighted AoI:
\begin{itemize}[\topsep=0pt]
\item $1\to3\to2\to4$, interleaving the pairs;
\item $1\to2\to3\to4$, sampling each pair back to back.
\end{itemize}

\begin{lemma}[Equal ages, unequal errors]\label{thm:order}
Both orders have the same weighted AoI at every time, and its long-run average, $12d$, is the minimum over $\Pi$. Under \emph{full history}, however, their long-run MSEs differ. In units of $d$, they satisfy
\begin{equation}\label{eq:orders}
\underbrace{8+4\sqrt{1-r^2}}_{\text{interleaved}}<\underbrace{8+r^2+2\sqrt{(1-r^2)(4-r^2)}}_{\text{back to back}}<12.
\end{equation}
\end{lemma}
\begin{proof}See Appendix~\ref{app:alternating} for the proof.\end{proof}
Under \emph{memory one}, both orders attain the MSE $12d$ (Theorem~\ref{thm:equivalence}). Under \emph{full history}, both improve on it, but a back-to-back reading of a correlated pair largely repeats the first reading, and this order incurs up to $12.5\%$ more MSE than the interleaved one. A weighted-AoI-optimal policy can thus be strictly suboptimal, which raises the question of \emph{how to sample and schedule optimally when age no longer suffices}.

\section{Sampling and Scheduling with Full History}\label{sec:control}
Age tracks only the latest samples, but under \emph{full history}, the MSE depends on all retained ones. Their number grows with each delivery, yet we prove that a fixed-size matrix, the posterior covariance, summarizes them (Section~\ref{sec:smdp}). We use it to decide which source to sample and when (Section~\ref{sec:sensitivity}).

\subsection{A Covariance-State SMDP}\label{sec:smdp}
In Kalman filtering, the sampling schedule alone determines the covariance~\cite{Kalman1960}, so the best schedule can be computed offline~\cite{Meier1967}. Random service times break this: the covariance becomes a random state that we control online through the source choice and the wait. It grows during each wait and service, and only our samples reduce it. We prove that this state still suffices: the sample values determine the estimate, yet optimal scheduling can ignore them. Let $\bm P(t)\triangleq\Cov(\bm W(t)\mid\bm V_{\full}(t),\mathcal T_t)\in\mathbb S_+^N$ (the $N\times N$ positive-semidefinite matrices) be the posterior covariance, $\bm P_i\triangleq \bm P(D_i)$ with $\bm P_0=\bm 0$, and $\bm e_m\in\mathbb R^N$ the $m$th standard basis vector.
\begin{theorem}[Covariance as a sufficient statistic]\label{thm:covariance}
Under \emph{full history}, restricting $\Pi_{\rm c}$ to $\Pi$ leaves the minimum long-run MSE unchanged. For every policy $\pi\in\Pi$, the MSE is $\epsilon_{\full}(t)=\tr \bm P(t)$, where $\bm P(t)=\bm P_i+(t-D_i)\bm\Sigma$ for $t\in[D_i,D_{i+1})$ and $\bm P_{i+1}=\Phi(\bm P_i,m_i,Z_i,Y_{i+1})$. Here, for $\bm P\in\mathbb S_+^N$, $m\in\mathcal N$, $z\ge0$, $Y>0$, and pre-sampling covariance $\bm Q=\bm P+z\bm\Sigma$,
\begin{equation}\label{eq:transition}
\Phi(\bm P,m,z,Y)=\bm Q-\frac{\bm Q\bm e_m\bm e_m^\top \bm Q}{Q_{mm}}+Y\bm\Sigma,
\end{equation}
and the rank-one term is zero when $Q_{mm}=0$.
\end{theorem}
\begin{proof}See Appendix~\ref{app:covariance} for the proof.\end{proof}
For diagonal $\bm\Sigma$, $\bm P(t)=\diag(w_1\Delta_1(t),\dots,w_N\Delta_N(t))$, so the posterior covariance extends the age vector to correlated sources. By~\eqref{eq:transition}, past samples affect the next covariance only through the current one, so we formulate Problem~\ref{prob:sched} as an SMDP with decision epochs $D_i$. To keep the action set compact, we bound the waits by a fixed $\bar z\in[0,\infty)$. The \emph{state} is $\bm P_i\in\mathbb S_+^N$, the \emph{action} is $(m_i,Z_i)\in\mathcal N\times[0,\bar z]$, the \emph{transition} is~\eqref{eq:transition}, the \emph{sojourn time} $Z_i+Y_{i+1}$ has mean $\bar\tau(z)\triangleq z+\mu$ given $Z_i=z$, and the \emph{cost} is the integrated MSE over the epoch, whose conditional mean follows from Theorem~\ref{thm:covariance} as
\begin{equation}\label{eq:epochcost}
c_0(\bm P,z)=(z+\mu)\tr \bm P+\tfrac{\tr\bm\Sigma}2(z^2+2\mu z+\mu_2).
\end{equation}

Its average-cost optimality equation is~\cite{LuqueVasquez1999}
\begin{equation}\label{eq:acoe}
h(\bm P)=\inf_{\substack{m\in\mathcal N\\ 0\le z\le\bar z}}\bigl\{c_0(\bm P,z)-\rho\bar\tau(z)+\E_Y\,h\bigl(\Phi(\bm P,m,z,Y)\bigr)\bigr\},
\end{equation}
where $\rho$ is the optimal average cost, $Y$ is a generic service time, and $h:\mathbb S_+^N\to\mathbb R$ is the relative value function. We give the conditions under which a solution yields an optimal policy in Appendix~\ref{app:covariance}. The state has $N(N+1)/2$ independent entries, so solving~\eqref{eq:acoe} on a grid is intractable even for moderate $N$, and the rank-one map couples the source choice and the wait. We therefore approximate $h$.

\subsection{A First-Order Scheduler}\label{sec:sensitivity}
We overcome both obstacles with a \emph{first-order Taylor expansion}, which replaces the unknown function $h$ by a single matrix and leaves at most one cubic equation per source (Theorem~\ref{lem:cubic}). At a fixed wait, the source choice enters~\eqref{eq:acoe} solely through the next covariance, so comparing sources requires only differences of $h$, which the expansion gives to first order. An expansion in the ages yields the wait in~\cite{Bedewy2021}. Ours, in the covariance, also ranks the sources. We replace the unknown rate $\rho$ by a trial rate $\lambda\ge0$, which we tune by simulation, with $c_\lambda(\bm P,z)\triangleq c_0(\bm P,z)-\lambda\bar\tau(z)$, and expand $h$ around a nominal state $\bm X$:
\begin{equation}\label{eq:taylor}
h(\bm P')\approx h(\bm X)+\tr\bigl(\bm C(\bm P'-\bm X)\bigr),
\end{equation}
where $\bm C\in\mathbb S_+^N$ approximates the gradient of $h$ at $\bm X$. We first solve for the action given $\bm C$ and then compute $\bm C$. Substituting~\eqref{eq:taylor} with $\bm P'=\Phi(\bm P,m,z,Y)$ into~\eqref{eq:acoe} and dropping constants, we show that the source choice enters the decision at state $\bm P$ only through the underbraced term:
\begin{equation}\label{eq:index}
\min_{\substack{m\in\mathcal N\\ 0\le z\le\bar z}}\ c_\lambda(\bm P,z)+\tr\bigl(\bm C[\bm Q+\mu\bm\Sigma]\bigr)-\underbrace{\frac{\bm e_m^\top\bm Q\bm C\bm Q\bm e_m}{Q_{mm}}}_{\textstyle\mathcal I_m^{\bm C}(\bm Q)},
\end{equation}
where $\bm Q=\bm P+z\bm\Sigma$ as in Theorem~\ref{thm:covariance}, and $\mathcal I_m^{\bm C}(\bm Q)$ is the \emph{index} of source $m$: the future cost that a sample of this source saves, to first order. We set it to zero when $Q_{mm}=0$. At a fixed wait, we sample the source with the largest index. For diagonal $\bm\Sigma$ and $\bm C=a\bm I$, the index ranks the sources by weighted age. We denote the objective of~\eqref{eq:index} by $H_m(\bm P,z)$.

To solve~\eqref{eq:index}, we find the best wait for each source and then compare the sources. Subtracting the index can make~\eqref{eq:index} nonconvex in $z$, yet we prove that at most three candidate waits remain for each source.
\begin{theorem}[Cubic waits]\label{lem:cubic}
At state $\bm P$, the best wait $z_m^\star\in\argmin_{0\le z\le\bar z}H_m(\bm P,z)$ for source $m$ is $0$, $\bar z$, or the largest root in $(0,\bar z)$ of the cubic equation
\begin{equation}\label{eq:cubic}
(z\tr\bm\Sigma+\beta_m)(P_{mm}+w_mz)^2+w_m\Gamma_m=0,
\end{equation}
where
\begin{equation}\label{eq:cubiccoef}
\begin{aligned}
\beta_m&\triangleq\tr \bm P-\lambda+\mu\tr\bm\Sigma+\tr(\bm C\bm\Sigma)-\mathcal I_m^{\bm C}(\bm\Sigma),\\
\Gamma_m&\triangleq\bm v_m^\top\bm C\bm v_m\ge0,\quad \bm v_m\triangleq\bm P\bm e_m-\tfrac{P_{mm}}{w_m}\bm\Sigma\bm e_m.
\end{aligned}
\end{equation}
Then $m^\star\in\argmin_{m\in\mathcal N}H_m(\bm P,z_m^\star)$ and $z_{m^\star}^\star$ solve~\eqref{eq:index}.
\end{theorem}
\begin{proof}See Appendix~\ref{app:taylor} for the proof.\end{proof}
Only correlation makes~\eqref{eq:cubic} cubic. Without it, $\bm v_m=\bm 0$, and the root $-\beta_m/\tr\bm\Sigma$ is a water-filling wait as in~\cite{Bedewy2021}.

Theorem~\ref{lem:cubic} solves~\eqref{eq:index} for a given $\bm C$. The expansion~\eqref{eq:taylor} takes $\bm C$ from the gradient of $h$, but $h$ is unknown. Since $h$ measures the future cost from each state, up to a constant, we predict this cost over the next $K=N$ epochs, one per source on average, and differentiate the prediction instead. Only for this prediction, we set all waits to zero and all service times to their mean $\mu$, and sample at state $\bm P$ the source
\begin{equation}\label{eq:refrule}
\bar m(\bm P)\in\argmax_{m\in\mathcal N}P_{mm}\Bigl(\frac{P_{mm}}{w_m}+\mu\Bigr).
\end{equation}
It adapts the Whittle index for weighted AoI~\cite{Kadota2018}, with $P_{mm}/w_m$ as the age of source $m$. From the nominal next state $\bar{\bm P}_0=\bm X=\Phi(\bm P,\bar m(\bm P),0,\mu)$, the predicted states are $\bar{\bm P}_{j+1}=\Phi(\bar{\bm P}_j,\bar m(\bar{\bm P}_j),0,\mu)$, and their cost is $V_K^{\rm ref}(\bm X)\triangleq\sum_{j=0}^{K-1}c_0(\bar{\bm P}_j,0)$. A small change in $\bm X$ generically leaves the predicted sources unchanged, so we differentiate this cost by the chain rule, which gives $\bm C{}=\nabla V_K^{\rm ref}(\bm X)\succeq0$ (Appendix~\ref{app:taylor}). With $K=1$, $\bm C=\mu\bm I$, and our scheduler is \emph{covariance-greedy}: the index is proportional to the variance that a sample removes. At each delivery, our scheduler thus computes $\bm C$, solves~\eqref{eq:cubic} for every source, and samples source $m^\star$ after the wait $z_{m^\star}^\star$, in $O(KN^2+N^3)$ operations.\footnote{Our scheduler only approximates the optimum, so an age-based schedule can still outperform it on some networks. Checking each decision against a given periodic age-based schedule rules this out (Appendix~\ref{app:taylor}).}

\section{Numerical Results}\label{sec:numerics}
\begin{figure}[t]
\centering
\includegraphics[width=\columnwidth]{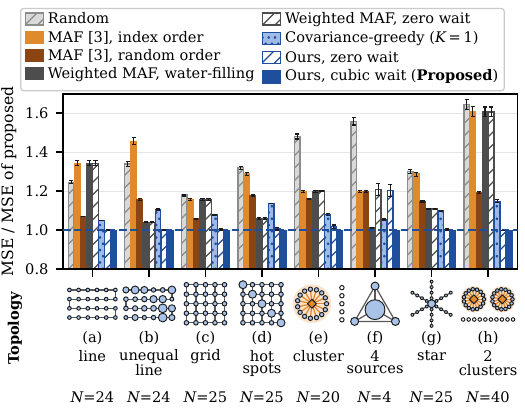}
\caption{Long-run \emph{full-history} MSE relative to our scheduler. In the thumbnails, node area grows with $w_k$, edges join adjacent sensors, spokes to a diamond mark sensors sharing a disturbance, and white nodes are independent. Bars average twenty runs with service times shared by all policies, and error bars show $95\%$ confidence intervals.}
\label{fig:topomse}
\end{figure}

We evaluate how much age-based scheduling loses under \emph{full history} on the eight topologies in Fig.~\ref{fig:topomse}. Every policy uses the same \emph{full-history} receiver, with MSE $\tr\bm P(t)$ from~\eqref{eq:transition}. The topologies vary the two effects that a scheduler must balance: correlation and unequal rates. Lines (a) and (b) of $24$ sensors and $5\times5$ grids (c) and (d) place sensor $k$ at integer position $\bm x_k$ with $\Sigma_{jk}=\sqrt{w_jw_k}\,\gamma^{\norm{\bm x_j-\bm x_k}}$ and $\gamma=0.9$; (a) and (c) have equal rates, (b) draws each $w_k$ log-uniformly from $[1,16]$, and (d) sets $w_k=8$ on the grid diagonal. Topologies (e) and (h) contain one and two clusters of $15$ sensors with pairwise correlation $0.98$ plus independent sensors, (f) has four sources with pairwise correlation $0.5$ and $\bm w=(16,1,1,1)$, and the hub of the star (g) has rate $16$. Service times are log-normal with mean $1$ and log-standard deviation $1.5$~\cite{Sun2020}.

We compare our scheduler with random scheduling, MAF, and weighted MAF, which samples the source with the largest $w_k\Delta_k$. Random scheduling draws a new source uniformly upon each delivery. MAF repeats one fixed order: the sensor index (index order) or a random permutation averaged over eight draws (random order). Each MAF rule waits by water-filling, tuned to minimize its (weighted) AoI~\cite{Bedewy2021}. We set $\bar z=40$ and tune $\lambda$ on separate runs (Appendix~\ref{app:sim}). To separate the effects of waiting and of looking ahead, we also include our scheduler and weighted MAF with zero wait, and ours with $K=1$, which is covariance-greedy.

Fig.~\ref{fig:topomse} shows that no age-based rule performs well on every topology. With equal rates, every cyclic order yields the same age, yet the MSE depends on the order, as Lemma~\ref{thm:order} predicts. The index order samples neighbors back to back, so each new sample largely repeats what the receiver knows, and it incurs up to $61\%$ more MSE than our scheduler. On lines (a) and (b), it even loses to random scheduling, whose weighted AoI is $67\%$ higher. A random order spreads consecutive samples across space and closes most of this gap on the lines, but it samples every sensor equally often, whatever its rate and correlation. Weighted MAF tracks unequal rates but ignores correlation. Our scheduler reads both effects from the posterior covariance: it interleaves samples across space, and it samples sensors with few correlated neighbors, such as line ends, more often than interior ones. It attains the lowest MSE on all eight topologies; the best age-based rule for each incurs $1\%$ to $19\%$ more. Both looking ahead and waiting reduce the MSE. Covariance-greedy scheduling looks only one sample ahead and incurs $5\%$ to $15\%$ more MSE. Waiting matters most for the four sources in (f), where zero wait costs $21\%$ more: a few short services already refresh every source, so an immediate sample adds little.

\section{Conclusion}\label{sec:conclusion}
We established that receiver memory decides whether age suffices for estimating correlated Wiener processes. Under \emph{memory one}, minimizing the weighted AoI is optimal however strong the correlation. Under \emph{full history}, it can be strictly suboptimal however weak the correlation. The posterior covariance then replaces the age vector as a sufficient state, and our scheduler on this state outperforms age-based rules in every topology we test.

\section*{Acknowledgment}
The authors verified all results and are fully responsible for this paper. ChatGPT (OpenAI), Gemini (Google), and Claude (Anthropic) helped with language polishing, code, and figures.

\clearpage
\appendices
\section{\texorpdfstring{Proof of Lemma~\ref{lem:estimator}}{Proof of Lemma 1}}\label{app:estimator}
Fix $\pi\in\Pi$ and $t$, and condition on $\mathcal T_t$. Because $\pi$ is signal-independent, $\mathcal T_t$ fixes the source indices $k_\ell$ and times $u_\ell$ of the retained samples, and $(\bm W(t),\bm V_{\mathcal H}(t))$ is a Gaussian vector; since $\bm W(0)=\bm 0$, it has zero mean. By~\eqref{eq:source}, $\Cov(W_{k_\ell}(u_\ell),W_{k_{\ell'}}(u_{\ell'}))=\Sigma_{k_\ell k_{\ell'}}\min\{u_\ell,u_{\ell'}\}$, and $\Cov(W_k(t),W_{k_\ell}(u_\ell))=u_\ell\Sigma_{kk_\ell}$ because $u_\ell\le t$; these give~\eqref{eq:gram}. Let $\widehat{\bm W}\triangleq\E[\bm W(t)\mid\bm V_{\mathcal H}(t),\mathcal T_t]$. Any causal estimator $\widetilde{\bm W}$ is a function of $\bm V_{\mathcal H}(t)$ given $\mathcal T_t$, so orthogonality gives
\begin{align}\label{eq:app-orth}
\E\bigl[\norm{\bm W(t)-\widetilde{\bm W}}^2\bigm|\mathcal T_t\bigr]&=\E\bigl[\norm{\bm W(t)-\widehat{\bm W}}^2\bigm|\mathcal T_t\bigr]\nonumber\\
&\quad+\E\bigl[\norm{\widehat{\bm W}-\widetilde{\bm W}}^2\bigm|\mathcal T_t\bigr].
\end{align}
The retained sampling times are positive and distinct: a sample taken at time $0$ equals $W_k(0)=0$ and carries no information, and $S_{i+1}\ge D_{i+1}=S_i+Y_{i+1}>S_i$ because a new request is issued only after the previous delivery. Hence $\bm K_{\mathcal H}$ is positive definite. Indeed, fix $\bm c\ne\bm 0$, let $u_{\ell^\ast}$ be the largest $u_\ell$ with $c_\ell\ne0$, and let $u'<u_{\ell^\ast}$ be the largest other retained sampling time, or $0$ if there is none. The increment $W_{k_{\ell^\ast}}(u_{\ell^\ast})-W_{k_{\ell^\ast}}(u')$ is independent of the remaining terms of $\bm c^\top\bm V_{\mathcal H}(t)$, so $\Var(\bm c^\top\bm V_{\mathcal H}(t))\ge c_{\ell^\ast}^2(u_{\ell^\ast}-u')\Sigma_{k_{\ell^\ast}k_{\ell^\ast}}>0$. Gaussian conditioning then yields~\eqref{eq:mmse}; with $n=0$, the conditional mean is the prior mean $\bm 0$. By~\eqref{eq:app-orth}, $\widehat{\bm W}$ minimizes the conditional MSE at every $t$ and hence the time integral in~\eqref{eq:joint}. The conditional covariance $t\bm\Sigma-\bm\Gamma_{\mathcal H}\bm K_{\mathcal H}^{-1}\bm\Gamma_{\mathcal H}^\top$ does not depend on the observed values, so its trace $\epsilon_{\mathcal H}(t)$ depends only on $t$ and $\mathcal T_t$.\hfill$\blacksquare$

\section{Proof of Theorem~\ref{lem:mse} and Lemma~\ref{thm:baseline}}\label{app:baseline}
Fix the design $\mathcal T_t$ and write $\bm W(t)=\bm V_1+\bm\xi$ with
$(\bm V_1)_k=W_k(U_k)$ and $\xi_k=W_k(t)-W_k(U_k)$.
Every retained set contains the latest sample of each source, so $\bm V_1$
is a linear function of $\bm V_{\mathcal H}$. Hence
\begin{align}\label{eq:app-errorcov}
\Cov(\bm W(t)\mid\bm V_{\mathcal H},\mathcal T_t)
&=\Cov(\bm\xi\mid\bm V_{\mathcal H},\mathcal T_t)\nonumber\\
&=\Cov(\bm\xi)-\bm L_{\mathcal H}\bm K_{\mathcal H}^{-1}\bm L_{\mathcal H}^\top,
\end{align}
where the second equality is the Gaussian projection formula. Since $\xi_k$ is an increment of length $\Delta_k$ with
variance rate $w_k$, $\tr\Cov(\bm\xi)=\sum_kw_k\Delta_k(t)$. The ZOH error is $\bm W(t)-\bm V_1=\bm\xi$, so this trace is the MSE of the ZOH, and~\eqref{eq:app-errorcov} proves~\eqref{eq:epsilon}. For a retained sample of source $k_\ell$ taken at time $u_\ell\le t$, only the overlap of $[U_k,t]$ and $[0,u_\ell]$ contributes, so $\Cov(\xi_k,W_{k_\ell}(u_\ell))=\Sigma_{kk_\ell}(u_\ell-U_k)^+$.

The proof of Theorem~\ref{thm:equivalence} also uses the following ordering of the gains.
\begin{lemma}[Fusion-gain ordering]\label{thm:baseline}
For every $\pi\in\Pi$, the fusion gain in~\eqref{eq:epsilon} is no smaller under \emph{full history} than under \emph{memory one}, is bounded by the weighted gaps $g_k=M-U_k$, and vanishes for diagonal $\bm\Sigma$:
\begin{equation}\label{eq:memoryorder}
0\le\mathcal G_1\le\mathcal G_{\full}\le\sum_k w_k g_k.
\end{equation}
\end{lemma}
\emph{Proof.} The gain is nonnegative because $\bm K_{\mathcal H}\succ0$.
The linear span of $\bm V_{\full}$ contains that of $\bm V_1$, so the
residual covariance of $\bm\xi$ decreases in the positive-semidefinite
order; taking traces gives $\mathcal G_1\le\mathcal G_{\full}$.
For the upper bound, $\bm L_{\mathcal H}$ and $\bm K_{\mathcal H}$
depend only on observation times not exceeding $M$, so the gain is the
same for every target time $t\ge M$. At target time $M$ the residual
error $\sum_kw_k(M-U_k)-\mathcal G_{\mathcal H}$ is nonnegative, so $\mathcal G_{\mathcal H}\le\sum_kw_kg_k$.
For diagonal $\bm\Sigma$, $\Sigma_{kj}=0$ for $j\ne k$, and every sample of source $k$ has $u_\ell\le U_k$, so $\bm L_{\mathcal H}=\bm 0$.\hfill$\blacksquare$

\section{Proof of Theorem~\ref{thm:equivalence}}\label{app:equivalence}
Let $M\triangleq\max_kU_k$ be the latest sampling time, $g_k\triangleq M-U_k\ge0$ the gap of source $k$, and $\bm g\triangleq(g_1,\dots,g_N)^\top$. We first bound the instantaneous \emph{fusion gain} for every timing record. We then prove Theorem~\ref{thm:equivalence}, which needs no moment condition on the ages, and show why it fails with signal-dependent waits.

\emph{A bound for every timing record.} Because the sources are Wiener processes, the latest values $\bm V_1\in\mathbb R^N$ satisfy
\begin{equation}
\begin{aligned}
\Cov(\bm V_1)&=\int_0^M\bm\Theta(s)\bm\Sigma\bm\Theta(s)\,\mathrm ds\\
&\succeq\lambda_{\min}(\bm\Sigma)\diag(U_1,\dots,U_N),
\end{aligned}
\end{equation}
where $\bm\Theta(s)\triangleq\diag(\mathbf 1\{s\le U_1\},\dots,\mathbf 1\{s\le U_N\})$ and the inequality follows from $\bm\Sigma\succeq\lambda_{\min}(\bm\Sigma)\bm I$. The samples with $U_k=0$ equal $W_k(0)=0$, and their columns in $\bm L_1$ vanish, so we drop them: $\bm K_1$ is the principal submatrix of $\Cov(\bm V_1)$ on the sources with $U_k>0$ and inherits this bound. Inverting it and using $(\bm L_1)_{jk}=\Sigma_{jk}(U_k-U_j)^+$, we obtain
\begin{equation}
\begin{aligned}
\mathcal G_1&=\tr(\bm L_1\bm K_1^{-1}\bm L_1^\top)\\
&\le\frac1{\lambda_{\min}(\bm\Sigma)}\sum_{(j,k):\,U_k>U_j}\Sigma_{jk}^2\,\frac{(U_k-U_j)^2}{U_k}.
\end{aligned}
\end{equation}
Let $a\triangleq\min_jU_j=M-\norm{\bm g}_\infty$. For $U_k>U_j$, we have $(U_k-U_j)^2/U_k\le(U_k-a)^2/U_k\le(M-a)^2/M$, because $x\mapsto(x-a)^2/x$ is nondecreasing on $[a,M]$. Hence,
\begin{equation}\label{eq:gain-global}
\mathcal G_1\le\kappa_{\bm\Sigma}\frac{\norm{\bm g}_\infty^2}{M},\qquad\kappa_{\bm\Sigma}\triangleq\frac{\sum_{j<k}\Sigma_{jk}^2}{\lambda_{\min}(\bm\Sigma)},
\end{equation}
for $M>0$, and $\mathcal G_1=0$ if $M=0$. This bound holds for every timing record, without any condition on the gaps.

\emph{A bound in calendar time.} Let $\Delta_{\max}(t)\triangleq\max_k\Delta_k(t)$. Since $M(t)\le t$, every gap obeys $g_k(t)=M(t)-U_k(t)\le\Delta_k(t)$, and $M(t)\ge t-\Delta_{\max}(t)$. On the event $\Delta_{\max}(t)\le t/2$, we have $M(t)\ge t/2$, and~\eqref{eq:gain-global} gives $\mathcal G_1(t)\le2\kappa_{\bm\Sigma}\Delta_{\max}(t)^2/t$. On the complementary event, Lemma~\ref{thm:baseline} gives $\mathcal G_1(t)\le\tr\bm\Sigma\,\Delta_{\max}(t)\le2\tr\bm\Sigma\,\Delta_{\max}(t)^2/t$. Thus, for every $t>0$,
\begin{equation}\label{eq:gain-pointwise}
\mathcal G_1(t)\le\frac{\bar\kappa}{t}\,\Delta_{\max}(t)^2,\qquad\bar\kappa\triangleq2\max\{\kappa_{\bm\Sigma},\tr\bm\Sigma\},
\end{equation}
which removes the random denominator $M(t)$.

\emph{Proof of Theorem~\ref{thm:equivalence}.} We compare two regimes. While the ages stay bounded, the gain vanishes as $t$ grows, so the MSE approaches the weighted AoI, whose long-run average is at least $\bar\Delta^\star$. While the ages are large, source $k$ keeps an MSE of at least $\alpha w_k\Delta_k(t)$ even if all other sources are known exactly, so the MSE stays above $\alpha\sum_kw_k\Delta_k(t)$, which then exceeds $\bar\Delta^\star$. Recall that $\bar\Delta(\pi)$ is the long-run weighted AoI of $\pi$, i.e., the objective of Problem~\ref{prob:sched} without the \emph{fusion gain}, and that $\bar\Delta^\star=\inf_{\pi\in\Pi}\bar\Delta(\pi)$. We prove~\eqref{eq:sandwich} and, for every policy $\pi\in\Pi$ with $\bar\Delta(\pi)<\infty$,
\begin{equation}\label{eq:gain-excess}
\limsup_{T\to\infty}\frac1T\,\E_\pi\!\int_0^T\mathcal G_1(t)\,\mathrm dt\le(1-\alpha)\bigl(\bar\Delta(\pi)-\bar\Delta^\star\bigr).
\end{equation}
These bounds give the theorem and its consequences in Section~\ref{sec:memoryone}. Taking infima in~\eqref{eq:sandwich} gives $\inf_{\pi\in\Pi}J_1(\pi)=\bar\Delta^\star$. If $J_1(\pi)=\bar\Delta^\star$, then~\eqref{eq:sandwich} and $\alpha>0$ force $\bar\Delta(\pi)=\bar\Delta^\star$. Conversely, if $\bar\Delta(\pi)=\bar\Delta^\star$, then $J_1(\pi)=\bar\Delta^\star$, and~\eqref{eq:gain-excess} shows that the time-average fusion gain vanishes.

Fix $\pi\in\Pi$ and write $\Delta_w(t)\triangleq\sum_kw_k\Delta_k(t)$, $w_{\min}\triangleq\min_kw_k$, and $\langle x\rangle_T\triangleq\frac1T\E_\pi\int_0^Tx(t)\,\mathrm dt$. Since $\mathcal G_1\ge0$,~\eqref{eq:epsilon} gives $J_1(\pi)\le\bar\Delta(\pi)$.

\emph{Step 1: private innovations.} We let an estimator of $W_k(t)$ observe, besides $\mathcal T_t$, the path of $W_k$ on $[0,U_k]$ and the paths of all other sources on $[0,t]$. These paths contain every retained sample, so the extra information cannot increase the MSE. The increment $\xi_k$ is independent of all increments before $U_k$, and given the increments of the other sources on $(U_k,t]$, it has variance $\Delta_k/(\bm\Sigma^{-1})_{kk}\ge\lambda_{\min}(\bm\Sigma)\Delta_k$. Summing over $k$ gives
\begin{equation}\label{eq:private}
\epsilon_1(t)\ge\lambda_{\min}(\bm\Sigma)\sum_{k\in\mathcal N}\Delta_k(t)\ge\alpha\,\Delta_w(t).
\end{equation}
Hence, $J_1(\pi)\ge\alpha\bar\Delta(\pi)$, so~\eqref{eq:sandwich} holds if $\bar\Delta(\pi)=\infty$. We assume $\bar\Delta(\pi)<\infty$ from now on.

\emph{Step 2: a fresh restart.} For $b\ge0$ and $t\ge b$, let $\Delta^b_k(t)\triangleq\min\{\Delta_k(t),t-b\}$ be the AoI of source $k$ that ignores the samples taken before $b$, and $\Delta^b_w\triangleq\sum_kw_k\Delta^b_k$. Let $\mathcal C(h)\triangleq\inf_{\pi'\in\Pi}\E_{\pi'}\int_0^h\Delta_w(t)\,\mathrm dt$ be the least expected weighted AoI accumulated over $[0,h]$. For $b\ge0$ and $h>0$, we show
\begin{equation}\label{eq:window}
\E_\pi\!\int_b^{b+h}\Delta^b_w(t)\,\mathrm dt\ge\mathcal C(h).
\end{equation}
Given the timing record and the randomization of $\pi$ up to $b$, the decisions of $\pi$ after $b$ form a randomized policy in $\Pi$ for a system started at $b$. A sample in service at $b$ was taken before $b$, so it leaves $\Delta^b$ unchanged, and its residual service time acts as a waiting time that is independent of $\bm W$ and of the later service times. Since $\Delta^b_k(t)=t-b$ until a sample of source $k$ taken at or after $b$ is delivered, $\Delta^b_w$ is the weighted AoI of this policy on $[b,b+h)$, which proves~\eqref{eq:window}.

\emph{Step 3: a lower bound over windows.} Fix $\theta\in(0,\alpha)$ and $h>0$, and let $q\triangleq(\epsilon_1-\theta\Delta_w)/(1-\theta)$. By~\eqref{eq:private}, $q\ge(\alpha-\theta)\Delta_w/(1-\theta)\ge0$. Let $\zeta\triangleq(1-\theta)\tr\bm\Sigma/(\alpha-\theta)$. For $t\in[b,b+h)$ with $t>0$, we show
\begin{equation}\label{eq:q-window}
q(t)\ge\Delta^b_w(t)-\frac{c_h}{t},\qquad c_h\triangleq\frac{\bar\kappa\,\zeta^2h^2}{(1-\theta)w_{\min}^2}.
\end{equation}
If $\Delta_w(t)\ge\zeta h$, then $q(t)\ge h\tr\bm\Sigma\ge\Delta^b_w(t)$, since $\Delta^b_k(t)\le t-b<h$. Otherwise, $\Delta_{\max}(t)\le\Delta_w(t)/w_{\min}<\zeta h/w_{\min}$, and~\eqref{eq:epsilon} and~\eqref{eq:gain-pointwise} give $q(t)=\Delta_w(t)-\mathcal G_1(t)/(1-\theta)\ge\Delta^b_w(t)-c_h/t$. For $T\ge2h$, let $n\triangleq\lfloor T/h\rfloor$. We apply~\eqref{eq:q-window} on the windows $[jh,(j+1)h)$ for $j=1,\dots,n-1$, use $q\ge0$ elsewhere, and invoke~\eqref{eq:window}:
\begin{equation}
\E_\pi\!\int_0^Tq(t)\,\mathrm dt\ge(n-1)\,\mathcal C(h)-c_h\log n.
\end{equation}
Dividing by $T$ yields $\liminf_{T\to\infty}\langle q\rangle_T\ge\mathcal C(h)/h$.

\emph{Step 4: concatenation.} We show $\bar\Delta^\star\le\liminf_{h\to\infty}\mathcal C(h)/h$. Round-robin requests with zero wait give $\mathcal C(h)=O(h)$. For $h>0$, we pick $\pi_h\in\Pi$ with $\E_{\pi_h}\int_0^h\Delta_w\,\mathrm dt\le\mathcal C(h)+1$ and build a policy that repeats cycles. Each cycle runs $\pi_h$, ignoring the samples taken before the cycle, until the channel is first idle at or after time $h$ into the cycle, which adds an overshoot $Y^{\rm o}\ge0$. The cycle then requests every source once with zero wait, which takes a time $Y^{\rm r}$, the sum of $N$ service times. The cycles start at renewal times, and a cycle depends on the earlier ones only through its initial ages, each at most the refresh time $\tilde Y^{\rm r}$ of the preceding cycle, which is independent of the current one. Relative to the window cost of $\pi_h$, the weighted AoI accumulated in a cycle has two extra terms. First, until source $k$ is refreshed at time $\tau_k$ into the cycle, its age exceeds $\Delta^b_k$ by at most $\tilde Y^{\rm r}$, which adds at most $\tilde Y^{\rm r}\sum_kw_k\min\{\tau_k,h\}$ over $[0,h)$. Second, the overshoot and the refresh round add at most $(Y^{\rm o}+Y^{\rm r})\Delta_w(h)+\tr\bm\Sigma\,(Y^{\rm o}+Y^{\rm r})^2/2$, where $\Delta_w(h)$ is the weighted AoI at time $h$ into the cycle. Because the AoI grows at unit rate, $\int_0^h\Delta^b_k\,\mathrm dt\ge\max\{\min\{\tau_k,h\}^2,\Delta^b_k(h)^2\}/2$, so $\E[\min\{\tau_k,h\}^2]$ and $\E[\Delta_w(h)^2]$ are $O(h)$. The overshoot is at most the service time $Y_\nu$ of the sample in service at time $h$. Wald's identity gives $\E[\nu]=O(h)$ and, for every $\varepsilon>0$, $\E[Y_\nu^2]\le\varepsilon h+\E[\nu]\,\E[Y_1^2\mathbf 1\{Y_1^2>\varepsilon h\}]$, so $\E[(Y^{\rm o})^2]=o(h)$ because $\mu_2<\infty$. By the Cauchy--Schwarz inequality, both extra terms are $o(h)$ in expectation, and the renewal-reward theorem gives a long-run weighted AoI of at most $(\mathcal C(h)+1+o(h))/h$. Hence, $\bar\Delta^\star\le\mathcal C(h)/h+o(1)$.

\emph{Step 5: conclusion.} Since $\mathcal G_1=\Delta_w-\epsilon_1=(1-\theta)(\Delta_w-q)$, Step~3 gives, for every $h>0$,
\begin{equation}
\limsup_{T\to\infty}\langle\mathcal G_1\rangle_T\le(1-\theta)\Bigl(\bar\Delta(\pi)-\frac{\mathcal C(h)}h\Bigr).
\end{equation}
We choose $h$ with $\mathcal C(h)/h$ arbitrarily close to $\liminf_{h\to\infty}\mathcal C(h)/h\ge\bar\Delta^\star$ (Step~4) and then let $\theta\uparrow\alpha$, which yields~\eqref{eq:gain-excess}. Since $J_1(\pi)=\limsup_T(\langle\Delta_w\rangle_T-\langle\mathcal G_1\rangle_T)\ge\bar\Delta(\pi)-\limsup_T\langle\mathcal G_1\rangle_T$, the lower bound in~\eqref{eq:sandwich} follows.\hfill$\blacksquare$

\emph{Signal-dependent waits.} Theorem~\ref{thm:equivalence} does not extend from $\Pi$ to $\Pi_{\rm c}$, because signal-dependent waits can turn \emph{memory one} into \emph{full history}. Let $\varphi$ be a Borel isomorphism from $\mathbb R^N$ onto $(0,1)$, and consider the waits $Z_i=2^{-i}\varphi(\bm V_1(D_i))$. When the sample taken at $S_i$ is delivered, the receiver learns $Z_i=S_i-D_i$ from $\mathcal T_t$ and recovers $\bm V_1(D_i)$. It thus knows every delivered sample, because each one is either retained or an entry of a recovered $\bm V_1(D_i)$. By Step~1 of Appendix~\ref{app:covariance}, its MSE is then $\tr\bm P(t)$, as under \emph{full history}. We apply these waits to the interleaved order of Lemma~\ref{thm:order}. As the waits vanish, the time between consecutive samples of a pair tends to $2d$. The map $f_\tau$ in~\eqref{eq:app-pairmap} is continuous in $\tau$ and has slope at most $r^2<1$ in $x$, so the long-run MSE equals its value without waits, $4d\bigl(2+\sqrt{1-r^2}\bigr)$, which is below $\bar\Delta^\star=12d$.

\section{\texorpdfstring{Proof of Lemma~\ref{thm:order} and the Single-Pair Case}{Proof of Lemma 2 and the Single-Pair Case}}\label{app:alternating}
\emph{Step 1: ages.} Both orders sample every source once in every four epochs of length $d$, so at every time their ages agree up to a relabeling of the sources. Right after a delivery, the four ages are $d$, $2d$, $3d$, and $4d$, and they grow at unit rate for a duration $d$. The long-run weighted AoI is thus $10d+4\cdot d/2=12d$.

We show that no policy in $\Pi$ attains less. Fix a sample path, and let $n_k$ be the number of samples of source $k$ delivered by time $T$. The age of source $k$ starts from zero, equals $d$ right after each of these deliveries, and grows at unit rate in between. The deliveries split $[0,T]$ into $n_k+1$ intervals, so the Cauchy--Schwarz inequality gives
\begin{equation}\label{eq:app-agebound}
\int_0^T\Delta_k(t)\,\mathrm dt\ge dT-\frac{d^2}2+\frac{(T-d)^2}{2(n_k+1)}.
\end{equation}
Each service takes a time $d$, so $\sum_kn_k\le T/d$ and $\sum_k1/(n_k+1)\ge16/(4+T/d)$. Summing~\eqref{eq:app-agebound} over the four sources, dividing by $T$, and letting $T\to\infty$, we obtain a long-run weighted AoI of at least $4d+8d=12d$.

\emph{Step 2: one pair.} Because $\bm\Sigma$ is block diagonal, the two pairs decouple, and we track one pair, whose sources are sampled alternately. Right after a sampling time, the sampled source has zero conditional variance given all samples taken so far. Let $x$ be the conditional variance of the other source of the pair. If the next sample of this pair is taken a time $\tau$ later, the conditional covariance just before it, ordered with the most recently sampled source second, is
\begin{equation}\label{eq:app-alternatingP}
\begin{bmatrix}x+\tau&r\tau\\r\tau&\tau\end{bmatrix}.
\end{equation}
Sampling the first source leaves the second with the variance
\begin{equation}\label{eq:app-pairmap}
f_\tau(x)\triangleq\tau-\frac{r^2\tau^2}{x+\tau},
\end{equation}
and the roles of the two sources exchange. The sum of the two conditional variances at an elapsed time $u\in[0,\tau)$ is $x+2u$, so it accumulates $x\tau+\tau^2$ over the interval. The map $f_\tau$ sends $[0,\infty)$ into $[0,\tau]$ and satisfies $0\le f_\tau'(x)=r^2\tau^2/(x+\tau)^2\le r^2<1$. Compositions of such maps are contractions, so under periodic spacings $x$ converges to a unique periodic solution.

\emph{Step 3: proof of~\eqref{eq:orders}.} Every sample is delivered a time $d$ after it is taken, so the MSE at time $t+d$ equals the sum of the four conditional variances at time $t$, given all samples taken by $t$, plus $d\tr\bm\Sigma=4d$. Under the interleaved order, each pair is sampled every $2d$, so $x$ converges to the fixed point $x_*=2d\sqrt{1-r^2}$ of $f_{2d}$. Each pair contributes a time average of $x_*+2d$, so $J_{\full}=4d+2(x_*+2d)=4d\bigl(2+\sqrt{1-r^2}\bigr)$.

Under the back-to-back order, the spacings of each pair alternate between $d$ and $3d$. Let $x_1$ and $x_3$ be the limits of $x$ right after the spacings $d$ and $3d$, so $x_1=f_d(x_3)$ and $x_3=f_{3d}(x_1)$. The unique nonnegative solution is
\begin{equation}
\begin{aligned}
x_1&=d\sqrt{1-r^2}\bigl(\sqrt{4-r^2}-\sqrt{1-r^2}\bigr),\\
x_3&=d\sqrt{1-r^2}\bigl(\sqrt{4-r^2}+\sqrt{1-r^2}\bigr).
\end{aligned}
\end{equation}
The state $x_3$ precedes a spacing of $d$, and $x_1$ precedes a spacing of $3d$. Over a cycle of length $4d$, each pair thus accumulates $(x_3d+d^2)+(3x_1d+9d^2)$, which gives
\begin{equation}
\begin{aligned}
J_{\full}&=4d+\tfrac12(x_3+3x_1+10d)\\
&=d\bigl(8+r^2+2\sqrt{(1-r^2)(4-r^2)}\bigr).
\end{aligned}
\end{equation}
Since $2-\sqrt{4-r^2}=r^2/(2+\sqrt{4-r^2})$, the back-to-back value exceeds the interleaved one by
\begin{equation}
r^2d\Bigl(1-\frac{2\sqrt{1-r^2}}{2+\sqrt{4-r^2}}\Bigr)>0.
\end{equation}
This excess is less than $d$, and the interleaved value is at least $8d$, so the relative excess is below $12.5\%$, which it approaches as $|r|\to1$. The back-to-back value remains below $12d$ because $2\sqrt{1-r^2}<\sqrt{4-r^2}$.\hfill$\blacksquare$

\emph{Single pair.} With one pair only, the argument of Step~1 shows that alternating zero-wait sampling attains the minimum weighted AoI, $4d$, and the arguments of Steps~2 and~3 with $\tau=d$ give $J_{\full}=d(3+\sqrt{1-r^2})$. The next lemma shows that alternation also minimizes the MSE among zero-wait schedules, for every service-time distribution. Lemma~\ref{thm:order} thus exploits the order of the two pairs.

\begin{lemma}[Optimality of alternation]\label{lem:alternation}
Let $N=2$ and $\bm\Sigma=w\bigl[\begin{smallmatrix}1&r\\ r&1\end{smallmatrix}\bigr]$ with $w>0$ and $0<|r|<1$, and let the service times be i.i.d.\ as in Section~\ref{sec:model}. Among the policies in $\Pi$ with $Z_i\equiv0$, the alternating schedule, which samples the source not sampled at the previous epoch, attains the smallest \emph{full-history} MSE $\epsilon_{\full}(t)$ at every time $t\ge0$ and for every realization of the service times. Hence, it minimizes $J_{\full}$ among these policies.
\end{lemma}
\emph{Proof.} Fix a realization of the service times with $\sum_iY_i=\infty$, which holds almost surely, and of the randomization. With zero waits, every policy samples at $S_i=D_i=Y_1+\dots+Y_i$, so all policies share the decision epochs. At $S_0=0$, the sample equals $W_{m_0}(0)=0$, and the posterior covariance is $\bm 0$. For $i\ge0$, let $x_i$ be the conditional variance of $W_k(S_i)$, for the source $k\ne m_i$, given the samples delivered by $D_{i+1}$; given these samples, $W_{m_i}(S_i)$ has zero variance, and $x_0=0$. Ordering the source sampled at $S_i$ second, as in~\eqref{eq:app-alternatingP}, we obtain
\begin{equation}
\bm P_{i+1}=\begin{bmatrix}x_i+wY_{i+1}&rwY_{i+1}\\ rwY_{i+1}&wY_{i+1}\end{bmatrix}.
\end{equation}
Hence, $\epsilon_{\full}(t)=x_i+2wY_{i+1}+2w(t-D_{i+1})$ for $t\in[D_{i+1},D_{i+2})$, and $\epsilon_{\full}(t)=2wt$ for $t\in[0,D_1)$ under every policy. Sampling the other source at $S_{i+1}$ gives $x_{i+1}=f_{Y_{i+1}}(x_i)$, and sampling the same source again gives $x_{i+1}=g_{Y_{i+1}}(x_i)$, where, for $y>0$ and $x\ge0$,
\begin{equation}
f_y(x)\triangleq wy-\frac{r^2w^2y^2}{x+wy},\qquad g_y(x)\triangleq x+(1-r^2)wy.
\end{equation}
For every $y>0$, $f_y$ is increasing on $[0,\infty)$, and
\begin{equation}
g_y(x)-f_y(x)=x\Bigl(1-\frac{r^2wy}{x+wy}\Bigr)\ge0.
\end{equation}
Let $y_0=0$ and $y_{i+1}=f_{Y_{i+1}}(y_i)$ be the sequence under alternation. We show by induction that $x_i\ge y_i$ under every zero-wait policy. The base case holds with equality. If $x_i\ge y_i$, then $x_{i+1}\ge f_{Y_{i+1}}(x_i)\ge f_{Y_{i+1}}(y_i)=y_{i+1}$. Since $\epsilon_{\full}(t)$ increases in $x_i$ on each epoch, alternation attains the smallest $\epsilon_{\full}(t)$ at every $t$. Integrating over $[0,T]$, taking expectations, and taking the limit superior yield the claim.\hfill$\blacksquare$

\section{Proof of Theorem~\ref{thm:covariance} and the Policy Class}
\label{app:covariance}
We first derive the covariance recursion for every policy in $\Pi_{\rm c}$, and then show that a policy in $\Pi$ attains the same MSE. Fix $\pi\in\Pi_{\rm c}$, and let $\mathcal O_t$ be the $\sigma$-field generated by $\mathcal T_t$, $\bm V_{\full}(t)$, and the randomization used by time $t$.

\emph{Step 1: covariance recursion.} We show by induction over $i$ that, given $\mathcal O_{D_i}$, $\bm W(D_i)$ is Gaussian with a covariance $\bm P_i$ that is a function of $\mathcal T_{D_i}$ alone. For $i=0$, $\bm W(0)=\bm 0$ and $\bm P_0=\bm 0$. Suppose the claim holds at $D_i$. The action $(m_i,Z_i)$ is $\mathcal O_{D_i}$-measurable. Let $\mathcal F_t$ be the $\sigma$-field generated by $\{\bm W(s)\}_{s\le t}$, all service times, and all randomization. The service times and the randomization are independent of $\bm W$, so $\bm W$ is a Wiener process with covariance rate $\bm\Sigma$ with respect to $\{\mathcal F_t\}$, and, by induction over $i$, $S_i$ and $D_i$ are stopping times with $\mathcal O_{D_i}\subseteq\mathcal F_{D_i}$. Since $D_i\ge Y_1+\dots+Y_i\to\infty$ almost surely, the epochs cover $[0,\infty)$. By the strong Markov property, the increments $\bm W(D_i+u)-\bm W(D_i)$, $u\ge0$, are independent of $\mathcal O_{D_i}$, of $(m_i,Z_i)$, and of $Y_{i+1}$. Hence, given $\mathcal O_{D_i}$ and the action, $\bm W(S_i)$ is Gaussian with covariance $\bm P_i+Z_i\bm\Sigma$. Observing $W_{m_i}(S_i)$ without noise yields the rank-one update in~\eqref{eq:transition}, and the conditional mean moves by $\bm Q\bm e_{m_i}(W_{m_i}(S_i)-\bar a_{m_i})/Q_{m_im_i}$, where $\bm Q=\bm P_i+Z_i\bm\Sigma$ and $\bar{\bm a}$ is the conditional mean of $\bm W(S_i)$. If $Q_{m_im_i}=0$, positive semidefiniteness gives $\bm Q\bm e_{m_i}=\bm 0$, so the sample is already known and changes neither. The increment over $(S_i,D_{i+1}]$ adds $Y_{i+1}\bm\Sigma$, so $\bm P_{i+1}=\Phi(\bm P_i,m_i,Z_i,Y_{i+1})$ is a function of $\mathcal T_{D_{i+1}}$. For $t\in[D_i,D_{i+1})$, $\mathcal O_t$ adds to $\mathcal O_{D_i}$ only randomization and the event $\{D_{i+1}>t\}$, which concerns the independent service time $Y_{i+1}$ and leaves the conditional law of $\bm W$ unchanged, so the conditional covariance is $\bm P_i+(t-D_i)\bm\Sigma$. Hence, given $\mathcal O_t$, $\bm W(t)$ is Gaussian with mean $\bm\Gamma_{\full}\bm K_{\full}^{-1}\bm V_{\full}(t)$ and covariance $\bm P(t)=p(t,\mathcal T_t)$ for a deterministic map $p$, where $\bm K_{\full}$ and $\bm\Gamma_{\full}$ are given by~\eqref{eq:gram} at the realized timing, since the recursions above are the sequential form of Gaussian conditioning on the realized sampling design. The mean is $\sigma(\bm V_{\full}(t),\mathcal T_t)$-measurable, so it equals the MMSE estimate $\E[\bm W(t)\mid\bm V_{\full}(t),\mathcal T_t]$, and the conditional MSE is $\tr p(t,\mathcal T_t)$. Note that the joint law of $(\bm V_{\full}(t),\bm W(t))$ given $\mathcal T_t$ need not be Gaussian under $\pi$; the claim concerns only the sequential posterior. The conditional MSE depends on $\mathcal T_t$ alone, so it equals $\epsilon_{\full}(t)$ for $\pi\in\Pi$, which proves the second claim.

\emph{Step 2: imitation.} The action space $\mathcal N\times\mathbb R_+$ is standard Borel, so the regular conditional distributions $Q_i(\cdot\mid h)\triangleq\mathbb P_\pi((m_i,Z_i)\in\cdot\mid\mathcal T_{D_i}=h)$ exist. Let $\bar\pi$ draw $(m_i,Z_i)$ from $Q_i(\cdot\mid\mathcal T_{D_i})$ using randomization independent of $\bm W$ and of the service times; then $\bar\pi\in\Pi$. Since $Y_{i+1}$ is independent of the past and of the action, the conditional law of $(m_i,Z_i,Y_{i+1})$ given $\mathcal T_{D_i}$ is the same under $\pi$ and $\bar\pi$. By induction and the Ionescu--Tulcea theorem, the timing processes $\{\mathcal T_t\}_{t\ge0}$ have the same law under both policies. By Step 1, the expected MSE integrated over $[0,T]$ equals $\E\int_0^T\tr p(t,\mathcal T_t)\,\mathrm dt$, a functional of the timing path, so it coincides under $\pi$ and $\bar\pi$ for every $T>0$. Taking the limit superior shows that $\pi$ and $\bar\pi$ attain the same long-run MSE. Since $\Pi\subseteq\Pi_{\rm c}$, the two infima over $\Pi_{\rm c}$ and $\Pi$ coincide, which proves the first claim.\hfill$\blacksquare$

\emph{Epoch cost.} By Step 1, an epoch that starts from $\bm P$ with wait $z$ has covariance $\bm P+u\bm\Sigma$ at elapsed time $u\in[0,z+Y)$. Integrating
$\tr(\bm P+u\bm\Sigma)$ over this interval and taking expectation over $Y$ gives
$\tr \bm P(z+\mu)+\tfrac{\tr\bm\Sigma}2(z^2+2\mu z+\mu_2)$, which is~\eqref{eq:epochcost}. The next covariance and the epoch cost depend on the past only through $\bm P$ and the action, so $\bm P$ is a controlled Markov state; the posterior mean enters neither.

\emph{Regular policies.} Problem~\ref{prob:sched} averages cost over elapsed time, whereas the SMDP accumulates costs over delivery epochs. Let $\Pi_{\bar z}\subseteq\Pi$ contain the policies with $Z_i\le\bar z$ almost surely. We call a policy $\pi\in\Pi_{\bar z}$ \emph{regular} if the
epoch averages $A(\pi)\triangleq\lim_{n\to\infty}\frac1n\sum_{i<n}\E_\pi c_0(\bm P_i,Z_i)$ and $B(\pi)\triangleq\lim_{n\to\infty}\frac1n\sum_{i<n}\E_\pi(Z_i+\mu)$ exist and are finite and their ratio equals the
calendar-time cost~\eqref{eq:problem}; the average duration $B(\pi)$ lies in $[\mu,\mu+\bar z]$. On this class, the optimal rate $\rho$ is the root of
$\inf_{\pi}\{A(\pi)-\rho B(\pi)\}=0$ over these policies, where $A$ and $B$ denote
the average epoch cost and duration~\cite{Dinkelbach1967}. Indeed, $F(a)\triangleq\inf_\pi\{A(\pi)-aB(\pi)\}$ satisfies $F(\rho)=0$ because $\mu\le B(\pi)\le\mu+\bar z$, and $F(a)\ge F(b)+\mu(b-a)$ for $a<b$, so this root is unique.
For the verification below, write $c_\rho(\bm P,z)\triangleq c_0(\bm P,z)-\rho\bar\tau(z)$. \emph{Verification.} Suppose $h$ is measurable, solves~\eqref{eq:acoe} with integrable successor values, and admits a regular measurable minimizing selector $f$. Suppose also that $\E_\pi|h(\bm P_n)|/n\to0$ for every regular $\pi\in\Pi_{\bar z}$, including $f$. By~\eqref{eq:acoe}, $\E_\pi c_\rho(\bm P_i,Z_i)\ge\E_\pi h(\bm P_i)-\E_\pi h(\bm P_{i+1})$ for every such $\pi$, with equality under $f$. Summing over $i<n$, dividing by $n$, and letting $n\to\infty$ give $A(\pi)-\rho B(\pi)\ge0$, with equality under $f$. Since $B(\pi)\ge\mu>0$, $J_{\full}(\pi)=A(\pi)/B(\pi)\ge\rho=J_{\full}(f)$.
\hfill$\blacksquare$

\section{\texorpdfstring{Reference Gradient, Proof of Theorem~\ref{lem:cubic}, and Safeguard}{Reference Gradient, Proof of Theorem 4, and Safeguard}}\label{app:taylor}
\emph{Reference gradient.} Fix reference sources $\bar m_j$ and waits $\bar z_j\ge0$, $j=0,\dots,K-1$. Let $\bar{\bm P}_0=\bm X$, $\bm Q_j=\bar{\bm P}_j+\bar z_j\bm\Sigma$, $\bar{\bm P}_{j+1}=\Phi(\bar{\bm P}_j,\bar m_j,\bar z_j,\mu)$, and $V_K^{\rm ref}(\bm X)=\sum_{j=0}^{K-1}c_0(\bar{\bm P}_j,\bar z_j)$. Our scheduler uses the reference rule~\eqref{eq:refrule} with ties broken by the smallest $m$, $\bar z_j=0$, and $K=N$, which for diagonal $\bm\Sigma$ ranks the sources by $w_m\Delta_m(\Delta_m+\mu)$, and the expansion point $\bm X=\Phi(\bm P,\bar m(\bm P),0,\mu)$, so $\bm X\succeq\mu\bm\Sigma\succ0$ even at $\bm P_0=\bm 0$. The rule maximizes finitely many continuous functions of the state, so, unless two sources tie, a small change in $\bm X$ leaves all predicted sources unchanged. At a tie, we keep the selected sources fixed. In both cases, $\bm C$ is the gradient for fixed sources, which we now compute. With $\bm\Lambda_j\triangleq\bm I-\bm Q_j\bm e_{\bar m_j}\bm e_{\bar m_j}^\top/(\bm Q_j)_{\bar m_j\bar m_j}$, define recursively
\begin{equation}\label{eq:backward}
\bm G_K=\bm 0,\qquad \bm G_j=(\bar z_j+\mu)\bm I+\bm\Lambda_j^\top\bm G_{j+1}\bm\Lambda_j .
\end{equation}
We show that $\nabla V_K^{\rm ref}(\bm X)=\bm G_0$. Fix $\bm Q\succ0$, a source $m$, and a symmetric direction $\bm H$. With $\phi(\bm Q)=\bm Q-\bm Q\bm e_m\bm e_m^\top \bm Q/Q_{mm}$,
\begin{align}\label{eq:app-differential}
\mathrm D\phi(\bm Q)[\bm H]&=\bm H-\frac{\bm H\bm e_m\bm e_m^\top \bm Q+\bm Q\bm e_m\bm e_m^\top \bm H}{Q_{mm}}\nonumber\\
&\quad+\frac{(\bm e_m^\top \bm H\bm e_m)\,\bm Q\bm e_m\bm e_m^\top \bm Q}{Q_{mm}^2}=\bm\Lambda\bm H\bm\Lambda^\top,
\end{align}
with $\bm\Lambda=\bm I-\bm Q\bm e_m\bm e_m^\top/Q_{mm}$. Since $\bm X\succ0$ and each step adds $\mu\bm\Sigma\succ0$, every $\bm Q_j$ is positive definite, so the reference recursion is differentiable in $\bm X$ and $\mathrm d\bar{\bm P}_{j+1}=\bm\Lambda_j(\mathrm d\bar{\bm P}_j)\bm\Lambda_j^\top$. With $\bm\Omega_0=\bm I$ and $\bm\Omega_{j+1}=\bm\Lambda_j\bm\Omega_j$, this gives $\mathrm d\bar{\bm P}_j=\bm\Omega_j(\mathrm d\bm X)\bm\Omega_j^\top$. The reference cost depends on $\bar{\bm P}_j$ through $(\bar z_j+\mu)\tr\bar{\bm P}_j$, so
\begin{equation}\label{eq:app-gradient}
\mathrm dV_K^{\rm ref}(\bm X)=\sum_{j=0}^{K-1}(\bar z_j+\mu)\tr\bigl(\bm\Omega_j^\top\bm\Omega_j\,\mathrm d\bm X\bigr).
\end{equation}
Hence $\nabla V_K^{\rm ref}(\bm X)=\sum_j(\bar z_j+\mu)\bm\Omega_j^\top\bm\Omega_j=\bm G_0\succeq0$, where the last equality follows by expanding~\eqref{eq:backward}. Each $\bm\Lambda_j$ is a rank-one modification of $\bm I$, so each backward step costs $O(N^2)$ operations. The terms $\lambda(\bar z_j+\mu)$ do not depend on $\bm X$, so charging them leaves the gradient unchanged.

\emph{Proof of Theorem~\ref{lem:cubic}.} Fix a source $m$, and let $p\triangleq P_{mm}$ and $\bm u\triangleq\bm\Sigma\bm e_m$, so that $\bm P\bm e_m=\bm v_m+(p/w_m)\bm u$ and $\mathcal I_m^{\bm C}(\bm\Sigma)=\bm u^\top\bm C\bm u/w_m$. Suppose first that $p>0$, and write $\bm q(z)=(\bm P+z\bm\Sigma)\bm e_m$ and $\kappa(z)=p+w_mz>0$. Since $\bm q=\bm v_m+(\bm u/w_m)\kappa$,
\begin{equation}\label{eq:app-division}
\begin{aligned}
&\mathcal I_m^{\bm C}(\bm P+z\bm\Sigma)=\frac{\bm q^\top \bm C\bm q}{\kappa}\\
&\quad=\frac{\Gamma_m}{\kappa}+\frac{2\bm u^\top \bm C\bm v_m}{w_m}+\frac{\bm u^\top \bm C\bm u}{w_m^2}\kappa.
\end{aligned}
\end{equation}
Differentiating~\eqref{eq:index} in $z$ gives
\begin{equation}\label{eq:derivatives}
\begin{aligned}
\partial_z H_m&=z\tr\bm\Sigma+\beta_m+\frac{w_m\Gamma_m}{\kappa^2},\\
\partial_z^2 H_m&=\tr\bm\Sigma-\frac{2w_m^2\Gamma_m}{\kappa^3}.
\end{aligned}
\end{equation}
Multiplying $\partial_zH_m=0$ by $\kappa^2>0$ gives~\eqref{eq:cubic}. Since $\Gamma_m\ge0$ and $w_m>0$, the second derivative is nondecreasing in $z$, so $\partial_zH_m$ is convex on $[0,\bar z]$. Its zeros are finitely many, because $\kappa^2\partial_zH_m$ is a cubic polynomial with leading coefficient $w_m^2\tr\bm\Sigma>0$. Let an interior point $z_0$ minimize $H_m(\bm P,\cdot)$ over $[0,\bar z]$. Then $\partial_zH_m$ vanishes at $z_0$ and is positive just after $z_0$. By convexity, it stays positive on $(z_0,\bar z]$, so $z_0$ is the largest root of~\eqref{eq:cubic} in $(0,\bar z)$. Every other minimizer is an endpoint. If $p=0$, positive semidefiniteness of $\bm P$ gives $\bm P\bm e_m=\bm 0$, so $\bm v_m=\bm 0$, $\Gamma_m=0$, and $\mathcal I_m^{\bm C}(\bm P+z\bm\Sigma)=z\,\mathcal I_m^{\bm C}(\bm\Sigma)$ for every $z\ge0$. Hence, $H_m$ is a quadratic in $z$ with leading coefficient $\tr\bm\Sigma/2$ and stationary point $-\beta_m/\tr\bm\Sigma$, which is the only nonzero root of~\eqref{eq:cubic}. Its minimizer over $[0,\bar z]$ is thus $0$, $\bar z$, or this root. Minimizing first over the wait for each source and then over the $N$ sources solves~\eqref{eq:index}.\hfill$\blacksquare$

\emph{Safeguard.} Our scheduler only approximates the optimum, so an age-based schedule can still outperform it. For example, with four sensors, $\Sigma_{jk}=\sqrt{w_jw_k}\,0.9^{|j-k|}$, $\bm w=(4,1,1,1)$, $Y\equiv1$, and $\bar z=0$, it incurs $1.9\%$ more MSE than weighted MAF. As a \emph{safeguard}, we check each decision against a periodic age-based schedule $\pi_0$, which samples source $\sigma_i$ at epoch $i$ with zero wait, where $(\sigma_i)$ has period $L$ and contains every source, e.g., the cyclic order of MAF. Upon each delivery, we compare two options: execute $(m^\star,z_{m^\star}^\star)$ and then follow $\pi_0$, or follow $\pi_0$ from now on. The difference in expected future cost is what this decision saves. These savings add up to our total saving over $\pi_0$. The safeguarded scheduler executes $(m^\star,z_{m^\star}^\star)$ if this total stays nonnegative, and takes the decision of $\pi_0$ otherwise.
\begin{lemma}[Safeguard]\label{lem:safeguard}
The safeguarded scheduler $\pi$ satisfies $J_{\full}(\pi)\le J_{\full}(\pi_0)$ for every service-time distribution.
\end{lemma}

\emph{Proof of Lemma~\ref{lem:safeguard}.} Following $\pi_0$ from covariance $\bm P$ at epoch $i$ yields $\bm R_i=\bm P$ and $\bm R_{j+1}=\Phi(\bm R_j,\sigma_j,0,Y_{j+1})$ for $j\ge i$. We prove that $\bm R_j$ forgets $\bm P$ and then construct the relative value function of $\pi_0$ and the saving of a decision.

\emph{Step 1: forgetting.} For $\bm k\in\mathbb R^N$ and $Q_{mm}>0$, let $\bm k_\star\triangleq\bm Q\bm e_m/Q_{mm}$. Expanding the left side gives
\begin{equation}\label{eq:app-joseph}
\begin{aligned}
&(\bm I-\bm k\bm e_m^\top)\bm Q(\bm I-\bm k\bm e_m^\top)^\top\\
&\quad=\bm Q-\frac{\bm Q\bm e_m\bm e_m^\top\bm Q}{Q_{mm}}+Q_{mm}(\bm k-\bm k_\star)(\bm k-\bm k_\star)^\top.
\end{aligned}
\end{equation}
If $Q_{mm}=0$, then $\bm Q\bm e_m=\bm 0$, and the left side is $\bm Q$ for every $\bm k$. The covariance right after a sample is thus the minimum over $\bm k$, in the Loewner order, of maps that are linear and nondecreasing in $\bm Q$, so $\Phi(\cdot,m,z,Y)$ is nondecreasing and concave. For given service times, $\bm R_j$ inherits both properties as a function of $\bm P$.

Let $\Psi$ map $\bm R_i$ to $\bm R_{i+L}$, and let $\tau\triangleq Y_{i+1}+\dots+Y_{i+L}$. By~\eqref{eq:transition}, a sample sets the variance of its source to zero, and this variance then grows by at most $w_m$ per unit time, so $\tr\Psi(\bm P)\le\tau\tr\bm\Sigma$. The last service adds $Y_{i+L}\bm\Sigma$. With $\Psi(\bm P)\preceq\tr\Psi(\bm P)\,\bm I$ and $\bm\Sigma\succeq\lambda_{\min}(\bm\Sigma)\bm I$, every $\bm P\in\mathbb S_+^N$ satisfies the two-sided bound
\begin{equation}\label{eq:app-window}
Y_{i+L}\bm\Sigma\preceq\Psi(\bm P)\preceq\nu\tau\bm\Sigma,\qquad\nu\triangleq\frac{\tr\bm\Sigma}{\lambda_{\min}(\bm\Sigma)}.
\end{equation}
Let $\eta\triangleq Y_{i+L}/(\nu\tau)\in(0,1]$. Suppose that $\bm P'\succeq(1-\omega)\bm P$ for some $\omega\in[0,1]$, which holds for every pair of covariances with $\omega=1$. By monotonicity, concavity, and~\eqref{eq:app-window},
\begin{equation}\label{eq:app-contract}
\begin{aligned}
\Psi(\bm P')&\succeq(1-\omega)\Psi(\bm P)+\omega\Psi(\bm 0)\\
&\succeq\bigl(1-(1-\eta)\omega\bigr)\Psi(\bm P).
\end{aligned}
\end{equation}
Each period thus multiplies $\omega$ by $1-\eta$, and by the same argument no step increases it. The values of $\eta$ over successive periods are i.i.d.\ and positive, so $\E[\omega]\le(1-\E[\eta])^n$ after $n$ periods. For $j\ge i+L$, the traces of $\bm R_j$ started from $\bm P$ and from $\bm P'$ are at most $\tr\bm\Sigma$ times the sum of the last $L$ service times, and they differ by at most $\omega$ times this bound. We take $\omega$ at epoch $j-L$, where it is independent of these service times. Hence, there exist $c<\infty$ and $\chi<1$ such that, for all $\bm P$, $\bm P'$, and $i$,
\begin{equation}\label{eq:app-forget}
|t_j(\bm P,i)-t_j(\bm P',i)|\le c\chi^{j-i},\qquad j\ge i+L,
\end{equation}
where $t_j(\bm P,i)\triangleq\E[\tr\bm R_j]$ with $\bm R_i=\bm P$.

\emph{Step 2: relative value.} By periodicity, $t_{j+L}(\bm P,i+L)=t_j(\bm P,i)$. Conditioning on $\bm R_{i+L}$ and applying~\eqref{eq:app-forget} from epoch $i+L$, we obtain $|t_{j+L}(\bm P,i)-t_j(\bm P,i)|\le c\chi^{j-i}$ for $j\ge i+L$. Hence, $t_j(\bm P,i)-\zeta_j$ decays geometrically in $j-i$ for some $\zeta_j$ of period $L$ in $j$, which by~\eqref{eq:app-forget} depends on neither $\bm P$ nor $i$. Let $\bar\zeta$ be the mean of $\zeta_j$ over one period, and let $\rho_0\triangleq\bar\zeta+\mu_2\tr\bm\Sigma/(2\mu)$. Since $\zeta_i-\bar\zeta$ sums to zero over one period, there are constants $g_i$ of period $L$ with $g_i-g_{i+1}=\mu(\zeta_i-\bar\zeta)$. With these constants, we define
\begin{equation}\label{eq:app-h0}
h_0(\bm P,i)\triangleq g_i+\mu\sum_{j\ge i}\bigl(t_j(\bm P,i)-\zeta_j\bigr).
\end{equation}
The series converges absolutely, and separating its first term gives the recursion
\begin{equation}\label{eq:app-poisson}
h_0(\bm P,i)=c_0(\bm P,0)-\rho_0\mu+\E_Yh_0\bigl(\Phi(\bm P,\sigma_i,0,Y),i+1\bigr),
\end{equation}
so $h_0$ is the relative value function of $\pi_0$. By Step~1, it is nondecreasing in $\bm P$, so $h_0(\bm P,i)\ge\underline h\triangleq\min_ih_0(\bm 0,i)$, and it grows at most linearly in $\tr\bm P$.

\emph{Step 3: saving.} At epoch $i$ and covariance $\bm P$, the expected future cost saved by taking a decision $(m,z)$ and then following $\pi_0$, instead of following $\pi_0$ from epoch $i$ on, is
\begin{equation}\label{eq:app-saving}
\begin{aligned}
\delta_i(\bm P,m,z)\triangleq{}&h_0(\bm P,i)-c_0(\bm P,z)+\rho_0\bar\tau(z)\\
&-\E_Yh_0\bigl(\Phi(\bm P,m,z,Y),i+1\bigr).
\end{aligned}
\end{equation}
By~\eqref{eq:app-poisson}, the decision $(\sigma_i,0)$ of $\pi_0$ saves nothing. Let $a_i$ be the total saving of the decisions before epoch $i$, with $a_0=0$. The safeguarded scheduler executes $(m^\star,z_{m^\star}^\star)$ if $a_i+\delta_i(\bm P_i,m^\star,z_{m^\star}^\star)\ge0$ and $(\sigma_i,0)$ otherwise, so $a_i\ge0$ for every $i$.

\emph{Step 4: $J_{\full}(\pi)\le\rho_0$.} By~\eqref{eq:app-saving}, $\int_0^{D_n}\tr\bm P(t)\,\mathrm dt-\rho_0D_n+a_n+h_0(\bm P_n,n)$ is a martingale in $n$. Hence, $\E_\pi[a_n]$ is the relative cost of following $\pi_0$ from the start minus that of making the first $n$ decisions of $\pi$ and then following $\pi_0$, i.e., the savings add up to what $\pi$ saves over $\pi_0$. We stop the martingale at $\min\{n_T,n\}$ with $n_T\triangleq\min\{n:D_n\ge T\}$, use $a_n\ge0$ and $h_0\ge\underline h$, and let $n\to\infty$ to obtain
\begin{equation}\label{eq:app-horizon}
\E_\pi\!\int_0^T\!\tr\bm P(t)\,\mathrm dt\le\rho_0\,\E_\pi D_{n_T}+h_0(\bm 0,0)-\underline h.
\end{equation}
Since $D_n\ge Y_1+\dots+Y_n$, $\E_\pi n_T=O(T)$. By Wald's identity, $\E_\pi Y_{n_T}\le\sqrt{\mu_2\,\E_\pi n_T}=O(\sqrt T)$, and $D_{n_T}\le T+\bar z+Y_{n_T}$. Dividing~\eqref{eq:app-horizon} by $T$ and letting $T\to\infty$ gives $J_{\full}(\pi)\le\rho_0$.

\emph{Step 5: $J_{\full}(\pi_0)=\rho_0$.} The decisions of $\pi_0$ save nothing, so Step~4 gives $J_{\full}(\pi_0)\le\rho_0$. Conversely, fix $n\ge1$, and for $j\ge nL$, let $\bm R_j^{(n)}$ be the covariance at epoch $j$ when $\pi_0$ restarts from $\bm 0$ at epoch $j-nL$. By monotonicity, $\tr\bm P_j\ge\tr\bm R_j^{(n)}$ under $\pi_0$, so the cost of epoch $j$ is at least $\tr\bm R_j^{(n)}Y_{j+1}+\tr\bm\Sigma\,Y_{j+1}^2/2$. This bound depends only on the last $nL+1$ service times, and its law has period $L$ in $j$, so its time average obeys the strong law of large numbers. Since $D_j/j\to\mu$ almost surely, Fatou's lemma gives $J_{\full}(\pi_0)\ge\bar\zeta^{(n)}+\mu_2\tr\bm\Sigma/(2\mu)$, where $\bar\zeta^{(n)}$ is the mean of $\E\tr\bm R_j^{(n)}=t_j(\bm 0,j-nL)$ over one period. By Step~2, $\bar\zeta^{(n)}\to\bar\zeta$ as $n\to\infty$, so $J_{\full}(\pi_0)\ge\rho_0$.\hfill$\blacksquare$

\emph{Computed savings.} We now bound the effect of numerical errors in the savings. When we substitute~\eqref{eq:epochcost} and~\eqref{eq:app-h0} into~\eqref{eq:app-saving}, the terms $g_i$ and $\zeta_j$ cancel, and
\begin{equation}\label{eq:app-compute}
\begin{aligned}
\delta_i(\bm P,m,z)={}&z(\rho_0-\tr\bm P)-\tr\bm\Sigma\Bigl(\frac{z^2}2+\mu z\Bigr)\\
&+\mu\sum_{j>i}\bigl(t_j(\bm P,i)-\E_Yt_j(\bm P',i+1)\bigr),
\end{aligned}
\end{equation}
where $\bm P'=\Phi(\bm P,m,z,Y)$. We truncate the sum at $j=i+H$ and average over $M$ independent service-time paths. By~\eqref{eq:app-forget}, the omitted terms sum to $O(\chi^H)$ uniformly in $\bm P$, and the sampling error is of order $1/\sqrt M$. Suppose that, given the past, each computed saving has a mean absolute error of at most $\varepsilon$. The safeguarded scheduler keeps the computed total nonnegative, so $a_n$ is at least minus the sum of the absolute errors over the first $n$ epochs, and Step~4 adds $\varepsilon\,\E_\pi n_T$ to the right side of~\eqref{eq:app-horizon}. Since $n_T\le\min\{n:Y_1+\dots+Y_n\ge T\}$, the elementary renewal theorem gives $\limsup_{T\to\infty}\E_\pi n_T/T\le1/\mu$. With Step~5, we obtain
\begin{equation}\label{eq:app-robust}
J_{\full}(\pi)\le J_{\full}(\pi_0)+\frac{\varepsilon}{\mu}.
\end{equation}

\section{Simulation Details}\label{app:sim}
\emph{Topologies.} In (a) and (b), $\bm x_k\in\{1,\dots,24\}$, and in (c) and (d), $\bm x_k\in\{1,\dots,5\}^2$. The rates of (b) are one draw, which we keep in all runs. In the order of the line, they are $5.66$, $12.03$, $8.59$, $1.87$, $2.30$, $11.27$, $1.01$, $9.75$, $9.12$, $3.66$, $2.32$, $2.16$, $2.03$, $3.43$, $4.05$, $4.64$, $15.80$, $9.00$, $5.61$, $15.52$, $1.82$, $1.56$, $5.46$, and $1.13$. Topologies (e) and (h) have unit rates and contain $5$ and $10$ independent sensors, respectively. In (g), six arms of four unit-rate sensors leave the hub, and two sensors $n$ hops apart have correlation $\gamma^n$.

\emph{Tuning.} All tuning uses four separate runs. Upon each delivery, MAF and weighted MAF wait until $\sum_k\Delta_k$ and $\sum_kw_k\Delta_k$, respectively, reach a threshold, which we tune to minimize the corresponding long-run AoI. The tuned thresholds are zero except in (e), where both equal $72.4$, and in (f), where they equal $12.9$ and $53.2$. We tune $\lambda$ to minimize the MSE. From (a) to (h), it equals $0.89$, $0.85$, $0.85$, $0.81$, $0.78$, $0.70$, $0.85$, and $0.40$ times the MSE of our scheduler with zero wait. We tune covariance-greedy scheduling in the same way, and it then waits only in (f). If we instead tune the thresholds to minimize the MSE, the best age-based rule still incurs $1\%$ to $19\%$ more MSE than our scheduler.

\emph{Runs.} Every run covers $20{,}000$ epochs, and we discard the first $1{,}000$. All policies share the service times of a run, so we divide each MSE by that of our scheduler in the same run and average these ratios over the $20$ runs. The error bars in Fig.~\ref{fig:topomse} are $95\%$ confidence intervals based on the $t$-distribution.

\end{document}